\documentclass{article}

\usepackage{PRIMEarxiv}

\usepackage[utf8]{inputenc}
\usepackage[T1]{fontenc}

\usepackage{hyperref}
\usepackage{url}
\usepackage{booktabs}
\usepackage{amsmath,amssymb,amsfonts}
\usepackage{nicefrac}
\usepackage{microtype}
\usepackage{lipsum}
\usepackage{fancyhdr}
\usepackage{graphicx}
\graphicspath{{media/}}
\usepackage{cite}
\usepackage[most]{tcolorbox}
\usepackage{multirow}
\usepackage{multicol}
\usepackage{enumitem}
\usepackage{fontawesome5}
\usepackage{array}
\usepackage{algorithmic}
\usepackage{textcomp}
\usepackage{comment}
\usepackage{xspace}
\usepackage{xcolor}

\usepackage{tabularx}
\usepackage{arydshln}

\newcommand{\concept}[1]{
\smallskip
\noindent \textbf{#1}
}
\newcommand{\easton}[1]{\textcolor{purple}{{\bf Easton:}  #1}\xspace}

\usepackage{csquotes}
\usepackage{url}

\newcommand{\say}[1]{\enquote{\emph{#1}}}

\newcommand{\q}[1]{
\begin{quoting}
    \hspace{1.5pt}
    \noindent\textit{``#1''}
\end{quoting}}

\newcommand{\rh}[1]{{\textcolor{red}{[rakib: #1]}}}

\newtoggle{diff}
 \toggletrue{diff}

\newcounter{boxcount}
\title{Privacy Challenges in Data Stewardship at Higher Education Institutions in the USA
}

\author{
\textbf{Easton Kelso}\\
\texttt{eakelso@asu.edu}\\
Arizona State University
\and
\textbf{Wenqi Shan}\\
\texttt{wenqis4@illinois.edu}\\
University of Illinois Urbana-Champaign
\and 
\textbf{Ece Gumusel}\\
\texttt{ece.g@rutgers.edu}\\
Rutgers University
\and\\
\textbf{Rakibul Hasan}\\
\texttt{rakibul.hasan@asu.edu}\\
Arizona State University
}

\begin{document}
\maketitle

\begin{abstract}
Higher education institutions (HEIs) have become complex ecosystems of digital technologies supporting education, research, human resource management, health, campus law enforcement, and other services. As these technologies collect enormous amounts of data from their users and the environment, 
there has been a surge in interest among researchers, practitioners, and private vendors to leverage this data for research and product development. However, HEIs are subject to legal and ethical obligations to ensure the privacy and safety of data subjects. 
How these obligations are carried out, and what challenges may bar their fulfillment, remain unexplored.

To address this gap, we conducted a semi-structured interview study with $26$ participants spanning HEI leadership, data stewards, and researchers at $17$ HEIs across the United States. Following a grounded theory approach, we discover that privacy and liability concerns are major factors data stewards consider before sharing data. However, a lack of a standardized process and expertise in data privacy mechanisms and threat modeling tools preclude them from accurately determining and quantifying privacy risks. Consequently, privacy is generally reduced to preventing unauthorized access to data, overlooking a broader range of harms. Both stewards and researchers resort to simple anonymization techniques to protect privacy, sometimes implemented incorrectly that had lead to breaches, and wished for expert support to implement advanced techniques. This situation favors sharing data with industry partners because they offer contractual safeguards and established connections as well as can boost institutional reputation. In contrast, critical research that might surface practices portraying the institution in a negative light are generally not supported.
We discuss the implications of our findings and provide concrete recommendations for the S\&P community, data stewards, and HEI leadership to meaningfully improve privacy and safety of institutional data.
\end{abstract}


\section{Introduction}


Digital technologies have become ubiquitous at US higher educational institutions (HEIs), supporting education, research, administration, campus living, health, immigration processes, and many more. Being embedded in everyday operations, they collect enormous amounts of data about students, faculty, and staff~\cite{datafication-HE, kelso2024trust,DDDM}. In recent years, interests in leveraging this data to improve student outcomes and increase operational efficiency have been growing in the government, academia, technology industry, and HEI leadership~\cite{analytics_improve,DDDM}. These interests are exemplified by joint statements,\footnote{One example is a 2022 statement jointly published by the Association for Institutional Research (AIR), EDUCAUSE (a nonprofit association), and
the National Association of College and University Business Officers. It emphasized using institutional data for making better strategic decisions, going as far as saying \say{For every year we fail to use data effectively...we threaten the financial sustainability of our institutions.}~\cite{jointStatement}.} large-scale research hubs (e.g., SafeInsights\footnote{\url{https://www.safeinsights.org/}}) and individual government funds (e.g., NSF fund for UMN center\footnote{\url{https://www.nsf.gov/funding/initiatives/ige/updates/transforming-graduate-education-data-driven-insights}}), university initiatives (e.g.,~\cite{ASULearning, UMICH}, 
and a plethora of new education technologies that offer ``data-driven'' insights (e.g.,~\cite{DataForTect, canvas-la, analytics_improve}). The recent AI (artificial intelligence) boom has further resulted in many HEI-industry partnerships and efforts to understand how AI contributes to learning and other institutional operations~\cite{canvas-la,ASUAI,USI}.


For these initiatives to succeed, HEIs need to share data with researchers and developers for both building research-informed technologies and evaluating them in scientifically robust manners. Sharing HEI data is not straightforward~\cite{open-data-grey-data}. The complex technology ecosystem at HEIs create an equally complex data infrastructure that includes information protected by specific regulations (see~\S\ref{hei-data}) or is otherwise very sensitive (e.g., financial or immigration records). Further, fine-grained data such as daily activities and network logs can, with clever manipulation, reveal unexpected details about the data subjects~\cite{kosinskiPrivateTraitsAttributes-2013, saeterosTextSpeaksLouder-2025, sukeiPredictingEmotionalStates-2021,staabLargeLanguageModels-2025, edtech-pets22,DDDM}; their potential misuse raises privacy and ethical concerns beyond regulatory compliance. 


To safely leverage institutional data, HEIs have started to form data governance teams that include HEI leadership, privacy and security professionals, IT personnel, and legal experts~\cite{jimCurrentStateDataGovernance2018, abbott2020gatekeepers}. They steward institutional data (we will refer to any member of a governance team as a ``data steward'') by overseeing the data lifecycle: collection, storage, use, and deletion~\cite{martius_out_2025, jimCurrentStateDataGovernance2018, abbott2020gatekeepers}. When researchers or technology developers request access to that data, stewards evaluate their proposals, conduct necessary privacy, security, and compliance assessments, and negotiate terms of sharing and subsequent maintenance~\cite{jimCurrentStateDataGovernance2018, abbott2020gatekeepers, kelso2024trust}. Thus, data stewardship involves responsibilities that are crucial to maintain privacy, compliance, and ethical standards in re-purposing institutional data for R\&D.
\textit{However, how do stewards evaluate R\&D proposals from privacy and compliance perspectives, how do they implement safe data sharing protocols, how do researchers perceive this process and protect the data post acquisition, and what challenges both groups face in doing so, remain to be studied}.

To fill this knowledge gap, we conducted a semi-structured interview study with $26$ participants at $17$ different HEIs ($14$ stewards, $8$ researchers, and $4$ with both roles) across the US. 
Following the grounded theory framework by Strauss~\cite{strauss1987qualitative}, we iteratively conducted these interviews and analyzed their transcripts. This analysis provides insights on the current governance structure, data-sharing process, and obstacles in addressing privacy and compliance requirements. Below, we summarize the main findings.

\textbf{Non-standardized process for data-sharing.}
HEIs do not yet have a well-formed, institution-wide guideline; consequently, stewards follow ad-hoc processes to evaluate risks from data sharing and those precesses remain undocumented. HEIs also lack a common data dictionary, impairing the identification and slicing of datasets relevant to a specific project; leading to instances of sharing excess data despite the best intention and efforts on the stewards' side.

\textbf{Main factors for sharing decisions.} When evaluating a proposal to share data for R\&D, all of our participants mentioned privacy and compliance as the most important factors (\S\ref{evaluation}). Other factors that were mentioned by most of the participants included the type of data and efforts required to prepare them, relationship with the requester (internal or external researcher or industry partner), and institutional reputation. 

\textbf{Challenges stewards face.} While the education sector has more regulatory and policy guidelines (both at state and institution levels, see~\S\ref{sec:regulations}), ironically, they create more uncertainty (rather than providing clarity) for the stewards (\S\ref{evaluation}); this is because laws are abstract guidelines that demand compliance without specifying what (not) to do, as opposed to, e.g., the e-commerce sector, which is much less regulated but numerous existing case laws provide concrete guidance. This uncertainty is exacerbated by the ``fear of unknown'' stewards have; stewards intuitively understand that shared data, even after anonymizing, may lead to unexpected leakages (e.g., re-identification or inferring sensitive attributes), but they lack a threat modeling or risk assessment tool to turn that abstract fear into quantified risks. These challenges forces stewards to focus on a narrow definition of privacy as \textit{preventing unauthorized access}, overlooking a broader range of privacy harms (see~\ref{sec:implications}). 


\textbf{Asymmetry in industry and academic collaborations.} The uncertain risk landscape prevents stewards from implementing proactive mitigation, and compels them to rely on legal contracts and trust relationships before sharing data. Legal contracts dictate subsequent use of data and may help to hold a party accountable in case of privacy breaches. This status quo favors collaborations with industry partners, who have existing connections and contracts. Industry partnership can further offer services at a discounted price, and boost institutional reputation through associations with big brands; both factors play a major role in collaboration decisions (\S\ref{evaluation}). However, as prior research shows~\cite{kelso2024trust, sins-omission}, contracts may only provide an illusion of privacy rather than a meaningful privacy. At the same time, the status quo is less supportive of academic research, either because it lacks contracts or trust relationships, or raises concerns about damaging institutional reputation if the findings may surface existing practices deemed to be inappropriate.




\textbf{Privacy mechanisms.} Before data is shared, most stewards pre-process it to anonymize, and some researchers perform further anonymization before sharing with collaborators---indicating both parties commitment to minimize privacy risks. However, they mainly apply mechanisms like hashing identifiers and generalization (e.g., using k-anonymity). We surface cases where, despite best intention and efforts, data was improperly processed and leaked sensitive attributes. Both groups are aware of the limitations of these techniques, and wished to get expert support for advanced mechanisms like differential privacy. 




 \smallskip
\noindent {\textbf{Contributions}}. This study explores a rapidly emerging but underexplored data-sharing context that impacts the privacy of millions of data subjects. It surfaces nuanced insights on how privacy concerns shape institutional data-sharing decisions, what barriers stewards and researchers face in protecting data, and the limitations of both the conceptualization of privacy and the mechanisms employed to protect it. With concrete recommendations, this study lays the foundation for improved governance of large-scale institutional data.


\section{Background and Related Work}
\subsection{Data and Governance}\label{hei-data}

Institutional data is generated by learning, research, and communication platforms, and technologies that support various services, including administrative, health, financial, immigration, and external collaborations~\cite{kelso2024trust}. This passively generated data is different from data that is created for or within a research project following a specific protocol, and has been termed as \textit{grey data}~\cite{open-data-grey-data}. Institutional data is managed through a complex network of stakeholders, systems, and governance layers across its life cycle. It often moves across internal institutional units (e.g., research labs, central IT services, compliance offices, external actors including third-party platforms, funding agencies, and other research partners) and is subject to U.S. federal statutes, state privacy laws, and funding requirements, which are operationalized through institutional policies that create a layered compliance system for managing legal, ethical, and funding-related constraints~\cite{llebot2023institutional,open-data-grey-data,schmit2021us}.


\subsubsection{Relevant U.S. Laws}\label{sec:regulations}
At the federal level, regulations such as FERPA establish baseline protections for education records~\cite{ferpaLaw}, while sector-specific laws like HIPAA~\cite{hipaa} and GLBA~\cite{pepper2024gramm} govern health and financial data where applicable. Also, federally funded research is subject to stringent compliance conditions attached to grants from agencies such as the National Science Foundation (NSF) and the National Institutes of Health (NIH); they require institutions to implement formal data management, security, and sharing plans. These requirements are reinforced through oversight mechanisms such as Institutional Review Boards (IRBs), which evaluate research protocols to ensure that human subjects’ data is collected, stored, and used in accordance with ethical and legal standards~\cite{educationIRGuidelines}. 

Many states have consumer and student data protection laws that extend beyond federal requirements. These laws affect institutional data practices, particularly for non-education records, digital platforms, and third-party service providers used by universities~\cite{ccpa1}. This creates a patchwork regulatory environment in which institutions must comply simultaneously with federal baseline protections and varying state-level privacy obligations, often necessitating localized compliance strategies depending on where students, researchers, or data subjects are located.

\subsubsection{Institutional Policies and Governance}
The institutional policy layer operationalizes both national and international compliance requirements into day-to-day research governance practices. Universities may implement data governance frameworks, information security policies, and data classification systems aligned with standards such as the National Institute of Standards and Technology (NIST) Cybersecurity Framework and SP 800-53 or SP 800-171 controls~\cite{NIST-PF,johan2019university,national2020security}. These frameworks guide how institutions manage risk across the data lifecycle, including collection, storage, sharing, and disposal, and realized 
through contractual obligations, audit requirements, and data use agreements that specify security controls, reporting duties, and restrictions on secondary use~\cite{kelso2024trust}. 
Despite this, HEIs lag in the maturity of data governance and analytics capabilities~\cite{borgmanDataBlindUniversities2022,webberBigDataCampus2020}. In response, HEIs have been increasingly establishing formal data governance structures (typically involving GRC, legal counsel, cybersecurity, privacy, and data engineering units) to manage data access, quality, and compliance~\cite{jimCurrentStateDataGovernance2018,weberOneSizeDoes2009}. 

\subsection{Related Work}
Research on institutional data stewardship is rare. Jim and Chang \cite{jimCurrentStateDataGovernance2018} provided an overview of data governance in higher education, describing common institutional structures and highlighting the increasing importance of formal governance frameworks in managing institutional data assets. Kelso~\textit{etal.} investigated how HEIs negotiate data use with technology vendors~\cite{kelso2024trust}. A complementary line of studies looked into how human subject data that is created as part a research project are managed. Guo~\textit{etal.} studied institutional guidelines to handle human-subject data, surfacing their inadequacy~\cite{guo_qualitative_2024}.
Huh-Yoo et al.~\cite{huh-yooItsWildWild-2020} examined IRB members’ perceptions of risk in digital research data and highlights how inconsistent and uncertain risk evaluations complicate data governance and oversight in academic environments.
Another study investigated how researchers de-anonymize human-subject data, identifying many practical challenges in data anonymization. Finally, one study~\cite{martius_out_2025} investigated data protection practices in usable security and privacy studies, highlighting how personal data handling decisions are influenced by visibility constraints, organizational boundaries, and the movement of data across systems and external platforms.



\smallskip
\noindent \textbf{Research Gap.} We did not find any research on privacy aspects of stewarding institutional data, which differs from research data in important ways. Research data is collected following a specific protocol (after ethics approval) and for a specific research purpose stated in that protocol. In contrast, institutional data is collected passively as part of daily operations, is typically much larger and diverse than data collected for a given study~\cite{open-data-grey-data, kelso2024trust}; it is often termed as ``Grey data'' when repurposed for R\&D~\cite{open-data-grey-data}. Research data is provided by human participants with full knowledge and consent, whereas institutional data captures people's unscripted lived experiences; thus, its use may demand greater care. Finally, ethics reviews for research data ends with the protocol evaluation, but data stewards are also responsible to implement the data-sharing protocol with privacy and security mechanisms (such as encryption and anonymization) that requires significant technical skills. Thus, it is both critical and timely to investigate how data stewards ensure privacy and safety of data subjects, and what challenges they face doing that.

\section{Methodology}
\begin{figure}
    \centering
    \includegraphics[width=.98\linewidth]{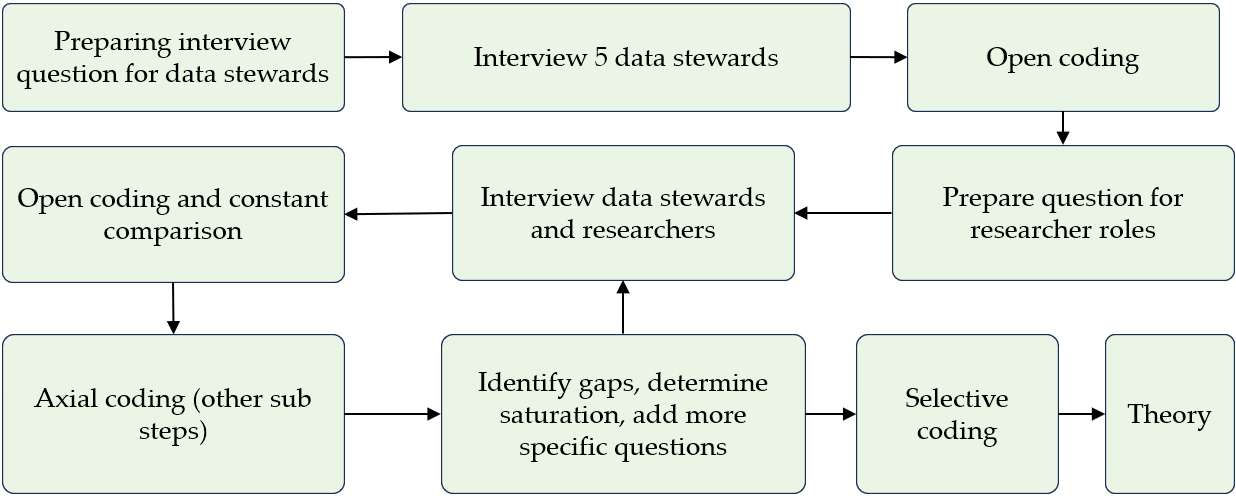}
    \caption{Iterative data collection and analysis process.}
    \label{fig:gt-process}
\end{figure}

We follow a grounded theory (GT) approach to conduct this study. GT is one of the most popular qualitative research methods to form a new theory (as opposed to verifying an existing theory) about a phenomenon grounded on data~\cite{chun2019grounded}. It is thus especially suitable in our case since, to the best of our knowledge, how HEI data stewards and researchers navigate collaborations has not been studied before and thus there is no theory or understanding of the process and associated challenges in the existing literature. GT allows the theory to be inductively constructed from data; it follows an iterative method where data collection and analysis are conducted simultaneously at multiple rounds so that not only data leads to a theory but also the emerging theory guides what data to collect next (i.e., theoretical sampling~\cite{chun2019grounded}). Concretely, in out study, participant sampling, data collection, different coding phases with constant comparison, identifying theoretical saturation and gaps, and adjusting questions, etc. all occurred iteratively, as shown in Figure~\ref{fig:gt-process}. 

GT has three variants; we followed the one developed by Strauss~\cite{strauss1987qualitative}. This is a revised version of the classical GT founded by Glaser and Strauss; it allows more flexibility in the coding and analysis phase~\cite{glaser2017discovery, stol2016grounded} (more details in \S\ref{sec:data-analysis}). 

\noindent \noindent \textbf{Researchers' Positionality and Expertise.} We state our background, knowledge, professional standing, and experience, as they might have influenced data collection and analysis steps~\cite{ortloffDifferentResearchersDifferent2023, sannonPrivacyResearchMarginalized2022, chatterjeeItShouldntBe2026}. All authors are experienced qualitative researchers in security, privacy, and institutional data governance, with interdisciplinary backgrounds spanning computer science, security informatics, information science, and law and policy. One author has additional professional experience in senior data stewardship and privacy leadership roles within R1 (research intensive) US universities, providing direct exposure to institutional data governance and research data management practices. While these experiences informed the development of the research questions and interpretive lens used in analysis, we exercised caution to avoid bias. Recruitment and interviews were conducted by junior researchers (without those exposures); they had exclusive access to the transcripts. Senior researchers participated in analysis after the initial coding phase. Further, while we reached out to our professional contacts to help recruit participants, no direct professional or personal contacts participated in the study (i.e., all participants were strangers to all authors).

\subsection{Questionnaire Preparation}\label{Interview_Q}




We developed two separate questionnaires: one for data stewards and the other for researchers; they explored common issues and experiences related to research data access from their respective perspectives. We summarize them below, see Appendices~\ref{DSQuestions} \&~\ref{RQuestions} for full questionnaires.

\noindent \textbf{Data Stewards.} For data stewards, we had 6 question blocks. 
The first block explored their institution's data governance framework, composition, and training process (if any). The next block asked about the existence of institutional guidelines to handle data access request, and the prevalence and nature of such requests. The third question block queried the process to evaluate data access requests, what are the primary factors that are considered, and the existence of or wish for technical and procedural support in that process. Participants were further asked if and how that process varies depending on the requester (e.g., internal vs. external researcher, private companies, etc.). Finally, the block included questions about participants' experience following the existing process, their attitude toward it, and how they would like to change it if they could. The next block asked if certain research projects were more likely to be supported for various reasons (e.g., the research questions, funding opportunities, etc.). The next block asked once the request is approved, how the access to the data is provided if there was any pre-processing steps (e.g., anonymization) and how they are carried out. The last block asked about their perception of privacy threats in sharing data, and how they are mitigated.

\noindent \textbf{Researchers.} The questionnaire for the researchers followed the same format and included similar questions rephrased to change the perspective. The first block asked question about their professional role and responsibilities. The next block queried their experience in requesting research data from HEIs, the challenges they faced in going through the evaluation process, and what aspects of that process they would want to change. It also asked about the research objectives associated with data requests, and if they found certain projects are more likely to get approval for data request. Next, they were asked how they get access to data (once approved) and how they subsequently protect it. These were followed up with questions about data retention period and challenges in meeting open science requirements. The next block asked about their experience with similar requests in the industry setting (if any). The final block asked about their perceptions of privacy risks to research data and how they attempted to mitigate them. 

\noindent \textbf{Iterative refinement of the questionnaires and sampling process.} Under the GT framework, we followed the \textit{Theoretical Sampling} process to collect data. Glaser and Strauss defined it as ``seeking and collecting pertinent data to elaborate and refine categories[...] until no new properties emerge,'' i.e., theoretical saturation is reached \cite{charmaz2006constructing}. This naturally leads to an iterative process as mentioned earlier and shown in Fig.~\ref{fig:gt-process}: we revised both questionnaires at multiple time points; these revisions modified questions to explore emerging categories in-depth, added new questions that asked about a specific category, and changed the orders of question blocks (e.g., questions were de-prioritized if they were not revealing any new code or category, i.e., approached theoretical saturation). These revisions were performed following the constant comparison method~\cite{charmaz2006constructing}, where after every few interviews, we coded the data and the new codes were compared with the existing codebook and memos to identify emerging, expanding, or saturating categories. 

For example, after coding the first $5$ interviews with data stewards, we realized that researchers' perspectives are needed to comprehensively understand research data sharing process and associated challenges. Thus, we created a separate questionnaire and started to invite researchers to our study. After the second batch of interviews involving both stewards and researchers, we identified an emergent category indicating a potential bias in supporting research projects. Thus, we added a question for data stewards that asked if research projects with certain objectives or other properties were more likely to get data access approval; parallely, a new question asked researchers if they had to modify research goal or questions to get a favorable outcome. Another example is, after $12$ interviews, we found that no new codes were being generated about institutional data governance frameworks; that means, this category reached theoretical saturation~\cite{charmaz2006constructing}. We further noted the emergence of several factors (e.g., privacy, data type) that played central roles in the decision process for data stewards. Thus, we made two changes: we de-prioritized questions about generic governance framework that were asked only if there was time, and added questions about specific factors (e.g., ``How much does privacy or compliance concerns shape your decision?''). Grounded theory explicitly encourages such iterative process where data collection probes are revised to reflect what came out of analyzing existing data~\cite{charmaz2006constructing}.

\subsection{Recruitment}




We recruited data stewards who shape research that rely on institutional data, and researchers who have experience collaborating with stewards (see recruitment text in Appendix~\ref{sec:invitation}). 
We note the significant challenges associated with reaching this target population. To address these challenges, we adopted an iterative process to recruit participants through various channels (explained below). 
We note that the use of multiple sampling methods is standard in S\&P research and encouraged for contacting hard to reach participants~\cite{serafini2023recruitment,kaur2022recruit,ortloff2025qualitative}. Recruitment was done until data saturation was reached. 

For the first round of interviews (the starting five) the authors utilized convenience sampling, reaching to potential participants using professional connections. 
After that round, we refined the questions and participation criteria using the data. To recruit suitable participants, we searched for data stewards by visiting university websites, and reached out to researchers who published on learning analytics, data governance, and privacy and ethics of institutional data use. 
We also posted our invitation to an EDUCAUSE forum\footnote{\url{https://www.educause.edu/}} to recruit data stewards and a Google group for data governors, researchers and practitioners. 
While we had one participant who also serves in IRB; we did not explicitly recruit more from this group since IRB evaluates research protocols without differentiating institutional and other data, and their approach has been already studied~\cite{huh-yooItsWildWild-2020}.

\subsection{Interview Protocol}
Interviews followed a semi-structured format, allowing the interviewer to skip questions that might have been already answered, or ask follow-up questions for greater details or clarifications, delve deeper into newly brought up topics, and explore emerging themes. This interviewing technique also follows the GT framework that allows for the data to speak for itself as new leads are discovered. 

Before each interview, participants were emailed two questions. The first question asked them to describe their current role and responsibilities. The second question encouraged them to reflect on their past experiences in requesting institutional data (for researchers) or handling such requests (for data stewards). Participants were requested to reply to the first question over email before the interview. Learning about their background helped us slightly customize the questionnaire to bring out the most out of the interview. Likewise, the second question allowed participants enough time to recall and reflect on their past experiences. 

Interviews were conducted over Zoom. At the beginning, participants provided verbal consent to proceed with the interview, and for the session being recorded. 
The sequence of questions slightly varied for each participant based on the flow of the conversation and participant's position. But the high level flow of questions was as follows: 1) data governance framework, 2) data access requests, 3) review process, 4) data transfer process, and 5) privacy threats and precautions. Questions were worded slightly differently for differing participant roles, such as data stewards v. researchers as discussed in \S~\ref{Interview_Q}.

 During the interview, participants were given ample time to ask clarifying questions and to gather their thoughts, ensuring their perspectives were accurately captured. Interviews lasted for about an hour on average. Participants were offered USD 50 as a token of appreciation; $6$ of them declined to receive it.

\subsection{Data Analysis}\label{sec:data-analysis}

As mentioned previously, interview data were analyzed in stages. After each batch of interviews, the audio recordings were transcribed using Zoom followed by a manual review to correct errors and remove any PII (personally identifiable information). Then the transcribed interviews were qualitatively coded as described below.

\subsubsection{Grounded Theory Approach} While coding, we followed Strauss's version of grounded theory framework~\cite{strauss1998basics}. 
It recognizes the subjective nature of qualitative data analysis, where the data collection and coding may be influenced by the researchers' positionality, allowing for more nuanced interpretations~\cite{strauss1998basics} (as opposed to the classic version that assumes that there is one way to analyze the data that will discover the ``objective'' theory and thus constraints the coding process~\cite{glaser2017discovery, stol2016grounded}). The authors' experience in data privacy research might have influenced the research questions and interpretation, making the Strauss's version more appropriate.

This version of GT involves three coding phases: open, axial, and selective coding, all co-occurring with data collection in batches to allow revising questions and theoretical sampling based on what concepts have been saturated and what new gaps were identified until a theory is developed~\cite{cole2022more,strauss1990basics, urquhart2010putting, chun2019grounded}. The authors deployed this process after every 3--5 interviews, where the authors conveyed together to revise the sampling process (e.g., focusing more on stewards with certain background or roles) if needed to fill gaps emerging in the codebook. Research questions were also refined as more information is uncovered~\cite{chun2019grounded}. 

Two authors conducted the open coding. The subsequent steps, including discussion and resolving ambiguities, merging duplicates, generating higher level categories, finding connections between categories (Axial coding), and identifying the core categories (Selective coding), were conducted in weekly meetings involving all authors. The following sections describe these steps.



\subsubsection{Open Coding}
Open coding is defined as \say{The analytic process through which concepts are identified and their properties and dimensions are discovered in data}~\cite{strauss1998basics}.
At the beginning of this step, two authors independently analyzed two interviews to develop an initial codebook. They then collaboratively clarified ambiguous or differing codes, removed duplicates, and merged similar codes into broader categories. Codes were generated in vivo and at the sentence level whenever possible to capture the full context.
This initial codebook was used as a stepping stone to continue analysis on two new transcripts and to assist with subsequent data collection for the future interviews. With each new transcript, new codes were added as participants brought their own experiences and thoughts on differing issues surrounding the topic. These codes were then compared with the current codebook and accompanying memos following the principles of constant comparison~\cite{memon2017application} to determine if new codes contradicted, supported (potentially leading to a theoretical saturation), or extended existing codes~\cite{chun2019grounded}. After these two rounds, the coders were able to independently perform open coding on the subsequent interviews. But they met at least twice every week to discuss the codebook and memos, and the whole team met once per week for the subsequent coding phases (discussed below).

We note that, for all coding steps, following guidelines for HCI researchers~\cite{mcdonald2019reliability, oktay2012grounded}, we omitted computing the inter-rater reliability (IRR). GT requires multiple iterations of interactions with small batches of data. Thus, IRR is typically absent from foundational grounded theory texts since codes act as an interim instead of the final result~\cite{grinter2010inter,muller2012grounded}. As new codes are created and new themes emerge, performing IRR becomes more difficult and takes away from the interpretation of the codes themselves~\cite{campbell2013coding, o2020intercoder}. Rather, the authors worked collaboratively as the Strauss variation stresses that data collectors should be engaged in all aspects of analysis, whether they coded the sections or not~\cite{strauss1987qualitative, urquhart2010putting}. Following this guideline, all authors participated in the Axial and Selective coding phases.


\subsubsection{Axial Coding} After completing or refining the codebook from open coding in batches, we conducted axial coding, which is \say{the process of relating categories to their subcategories}~\cite{strauss1998basics}. We followed Strauss and Corbin's definition of axial coding as a way to investigate relationships between concepts and categories found in the open coding phase~\cite{strauss1990basics}. This means identifying higher level categories or phenomenons and subcategoreis that connect to them across any of the five main axes: \textit{causal conditions}, \textit{contextual factors}, \textit{intervening conditions}, \textit{interaction strategies}, and \textit{consequences}~\cite{strauss1990basics, strauss1987qualitative, vollstedt2019introduction}. The resulting categories and sub-categories and their relationships were represented using affinity diagrams~\cite{lucero2015using}, showing causal and other types of relationships among categories, on a shared Miro board\footnote{\url{https://miro.com/}}. For example, open codes, such as ``lacking expertise in data privacy'' and ``synthetic data wants'' were included in a higher level category describing ``Data Anonymization Challenges'' that was a direct causal condition for another category ``Stakeholder Misalignment.'' These draft diagrams were discussed in weekly meetings to examine if the categories and relationships fit together, and if they agree with the raw data using negative case analysis~\cite{emigh1997power}. 
After each iteration of axial coding, we looked for theoretical saturation, which we observed between 21st and 23rd interviews. The subsequent interviews confirmed that all categories were stable and no new categories were emerging. 

\subsubsection{Selective Coding}
The final step is selective coding to create the \textit{core concept} that Strauss defines as \textit{``the central phenomenon around which all other categories are integrated''}~\cite{strauss1990basics}. It summarizes the categories and the relationships among them, and acts as the basis of the theory grounded on data. 
It was collaboratively drafted by all authors once theoretical saturation was reached for all categories; the core concept describes \textit{how privacy, compliance, and reputation concerns disfavors collaborations, especially with academic researchers, which, ironically, in turn undermines privacy and safety of institutional data}. 
After several refinements and comparisons against raw codes and memos, all authors agreed on the final theory, which is explained in~\S\ref{discussion}. 


\begin{table*}[!ht]
\caption{Study Participants' Demographics and Backgrounds. Those with both stewardship and researcher roles are denoted by `B'. ``G'' denotes gender, ``Reg.'' represents the geographic location of the university (e.g., East, Midwest, etc.).}
\label{tab:Sdemo}
\centering
\renewcommand{\arraystretch}{1}
\setlength{\tabcolsep}{2.75pt}
\newcolumntype{Y}{>{\centering\arraybackslash}X}
\begin{tabular}{p{.5cm} p{.5cm} p{1cm} p{.75cm} p{3.75cm} p{2cm} p{1cm} p{5.5cm}}
\toprule
\noindent \textbf{ID} & \noindent \textbf{G} & \noindent \textbf{Univ.} & \noindent \textbf{Reg.} & \noindent \textbf{Job Type} & \noindent \textbf{Experience} & \noindent \textbf{Edu } & \noindent \textbf{Primary Responsibility (for Stewards) or Research Focus (for Researchers)} \\
\midrule
S1  & M & Public  & W  & Data Steward        & 4 yrs  & MS   & Subject matter expert for research datasets and data governance \\
S2  & F & Public  & N  & Accounting          & 1 yr   & MS   & Accounting for Facilities and Services, data alignment \\
S3  & F & Public  & S  & Director            & 20 yrs & BS   & Oversees compliance of research data with state, federal, and local regulations \\
S4  & F & Private & S  & Director            & 20 yrs & MS   & Leads reporting for state, federal, and other entities; improves data accessibility \\
S5  & M & Public  & N  & Cybersecurity       & 7 yrs  & BS   & Consults development teams on cybersecurity \\
S6  & M & Public  & MW & Manager             & 3 yrs  & BS   & Supports research involving data security requirements such as controlled unclassified data \\
S7  & M & Public  & E  & Administrator       & 1 yr   & MS   & Program administration for learning analytics involving sensitive student and institutional data \\
S8  & M & Public  & S  & Director            & 20 yrs & MS   & Director of Red Team responsible for IT security \\
S9  & F & Private & S  & Director            & 15 yrs & Ph.D & Director of research overseeing all research activities \\
S10 & M & Public  & N  & Security Officer    & 1 yr   & MS   & Primary representative for institutional cybersecurity and data privacy matters \\
S11 & F & Public  & W  & Librarian           & 2 yrs  & MA   & Develops and manages research data publication focusing on reproducibility and open science \\
S12 & M & Public  & E  & Director            & 18 yrs & Ph.D & Oversees institutional performance analysis to identify gaps and challenges \\
S13 & M & Private & E  & Assistant Director  & 10 yrs & Ph.D & Oversees institutional research and non-academic units and maintains the data warehouse \\
S14 & F & Public  & E  & Director            & 15 yrs & Ph.D & Creates policies and procedures for operations, clarity, and accountability \\
B1  & F & Public  & W  & Manager             & 8 yrs  & M.Ed & Supports online faculty and research on improving online education \\
B2  & F & Public  & S  & Assistant Director  & 15 yrs & Ph.D & Implements research-backed teaching strategies and educational tools \\
B3  & F & Public  & N  & Senior Consultant   & 2 yrs  & Ph.D & Supports faculty through workshops and project management \\
B4  & F & Public  & W  & Research Lead       & 3 yrs  & MA   & AI integration and measurement \\
R1 & F & Public  & N & Post-Doc                & 2 yrs  & Ph.D & Learning analytics \\
R2 & M & Private & E & Associate Professor     & 9 yrs  & Ph.D & Learning analytics \\
R3 & F & Public  & W & Research Scientist      & 2 yrs  & Ph.D & Educational technology \\
R4 & F & Public  & W & Research Analyst        & 4 yrs  & MA   & Multidisciplinary research \\
R5 & F & Public  & W & Senior Research Manager & 4 yrs  & MA   & Policy \\
R6 & M & Public  & S & Research Associate      & 2 yrs  & MA   & Educational technology \\
R7 & F & Public  & W & Research Associate      & 3 yrs  & MS   & Learning analytics \\
R8 & F & Public  & N & Research Professor      & 20 yrs & Ph.D & Learning analytics \\
\bottomrule
\end{tabular}
\end{table*}



\section{Results}

This section reports results from the study. We start with participants' demographics and their professional responsibilities, and then subsequently explore the process of evaluating collaboration requests, researchers' experience with that process, and once a request is approved, how data and its privacy are maintained.

\subsection{Participants' roles and the high-level governance structure}

Participants' demographics and job responsibilities are reported in Table~\ref{tab:Sdemo}. Note that, \textit{S} denotes stewards, \textit{R} denotes researchers, and \textit{B} denotes participants who have both roles, i.e., they are responsible to govern datasets and also conduct research using institutional data (which may be different than the data they steward for). 

As Table~\ref{tab:Sdemo} shows, the job titles and the main responsibilities of the data stewards vary substantially, ranging from managing specific datasets, to preparing institutional analytics, to overseeing the research portfolio of an entire institution. 
HEIs generate many datasets that may be separately managed, and typically employ multiple data stewards; as B2 stated \say{[there are] maybe 10 different trustees over all the different kinds of data.} 
Each data steward is responsible for a specific (set of) dataset(s); and coordination across stewards within an institution is loose, since units (e.g., departments and schools) may independently procure technologies, and data generated in different contexts (e.g., course registration vs. health center visits) are typically kept separate.
While stewards are responsible to oversee all aspects of governing the datasets they guard, note that, Table~\ref{tab:Sdemo} does not include \textit{supporting collaborations} among their key official responsibilities, and several participants said that they have to work in their personal time to assist researchers. 

Among the researchers, six focus on learning analytics, including privacy and ethics of institutional data use for learning science. Two researchers predominantly focus on security and privacy who previously worked with institutional data.

In most cases, governance bodies were created as a response to the recent surge in interest to leverage institutional data for various purposes; B2 sums up this development by saying \say{our vision includes that we have a responsibility to protect data, but we also have a responsibility to use the data that we have to improve practices across campus, to improve stakeholder experiences and outcomes... you also want to leverage that data for good.} Thus, most HEIs yet to develop a governance framework, and data stewards are given the freedom to create their own. Many participants ($n=8$) further added that they need to make consequential decisions about the protection and use of large datasets, but are not offered any formal training to develop the expertise. 
Furthermore, while stewards enjoy the freedom to establish a framework that works for themselves, they lack time to document that, which disrupts the workflow if the steward gets replaced by another. 

Governance does not end with managing or sharing data; three stewards mentioned that they play a more active role in facilitating research than simply allowing access to data. B3 stated that \say{I feel like my duty is to help sort of educate people... So for me, my role is often less about saying yes or no to data access, but more about helping people ask better questions, use data responsibly, and protect students whilst still enabling innovation.} S8 said that \say{sometimes [requesters] don't know what they want. So we try to help, we try to figure it out, which is difficult sometimes...we try to help them narrow it down and understand what are you exactly looking for.} In sum, despite facilitating research not being among their primary job responsibilities, data stewards go out of their way to help researchers both as a collaborator and a consultant.

\subsection{Process for requesting, evaluating, and sharing data}
\label{process}
\begin{figure}
    \centering
    \includegraphics[width=1\linewidth]{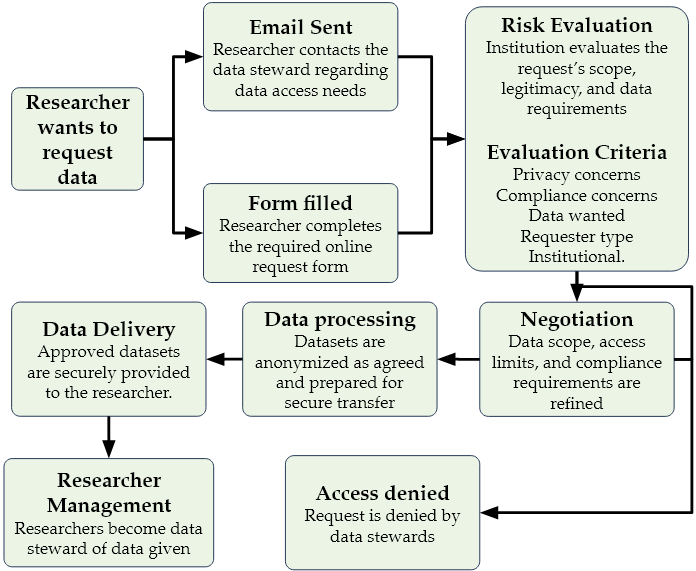}
    \caption{Life-cycle of institutional data sharing.}
    \label{fig:life-cycle}
\end{figure}

 HEIs have high-level standard processes for receiving and handling data requests (Figure~\ref{fig:life-cycle}), but, as we describe below, the details vary across and within institution. 

\subsubsection{Request process}
Data requests can be sent through direct emails, mentioned by seven data stewards; or a ticketing system (mentioned by four) where the requester needs to fill out a form. Five stewards allow both options. In either case, the requester is required to provide details about their needs and reasoning behind their request. Only four of the institutions advertised data through dedicated websites and points of contact.
It is on the requester to find out which form they need to fill out or data steward they need to contact, especially if there is no centralized website for requests. 
With the decentralized nature of the process, and data stewards having their own process, requesters experienced intense frustration, B1 mentioned
\say{we just don’t know who to contact or where to go to request it. It’s not that there isn’t a process, it’s that there are so many processes that it’s really hard to find the right document to fill out.} 

After the initial request, subsequent steps vary across institutions and the data steward in question. For example, some may require requesters to have an approved IRB before they respond, while others may engage with researchers in interview-like conversations to better understand their project, yet others may not respond at all if they already have made a decision to deny that request (based on criteria explained below). 

\subsubsection{Request evaluation process}
\label{evaluation}
Despite a non-standardized evaluation process, we found that stewards rely on several common factors during that process. However, stewards vary in how much they weigh each of these factors; we describe them below.

\concept{Privacy concerns and compliance requirements.}
Any HEI that receive federal funds in any form must comply with FERPA. Thus, it is not surprising to see that all 18 data stewards took legal compliance into account while evaluating requests. 
As B4 mentioned \say{education is more regulated than, say, [e-commerce]} and S5 said \say{all data has to respect FERPA}. Unfortunately, FERPA has been widely regarded to be vague and incomprehensive~\cite{zeide2015student, russell2018transparencystudentdata} and there is a lack of legal precedence based on FERPA. This means, it is unclear exactly what data can be shared, with who, and when. Stewards have to make these decisions, which they do not feel comfortable doing. As S5 stated \say{everyone's a little nervous with this kind of data. There's not a lot of case law about it}. If the compliance requirement is misunderstood, stewards might need to take personal liability for making the ``wrong'' decision. As S13 said, \say{it's in the back of your mind, can I lose my job if I [grant this request]?}. Thus, while education data is more regulated, it is unclear \say{what information is acceptable to realize as opposed to e-commerce where it is very obvious what data we should or should not have access to} (B4)  as e-commerce has numerous legal cases and guidelines on how to follow them from the Federal Trade Commission. 
Due to this uncertainty, stewards play safe. B4 continued that their team rejects collaborations \say{not because we know exactly what policy or regulation we will be violating but because people fear that we might be violating \textit{some} policies} (emphasis added).

Some stewards mentioned privacy risks (e.g., re-identification) beyond direct compliance violation. S11 and S8 expressed concerns about non-identifying data, S8 stated how granting access to sensitive data could lead to people being \say{persecuted for whatever reason if the data were mishandled and they were re-identified} because \say{you can learn a lot about an individual [from their data].} 

While compliance requirements and liability mostly shapes their decision, a couple of stewards regarded privacy protection as an obligation.  
S5 noted that \say{there's an understanding that there's a privacy obligation} from students that HEIs will keep their data protected. Privacy concerns may even preclude stewards sharing data that was originally intended to be used for research. For example, B4 oversees a recent effort to provide various chat bots in courses and then use chat data to understand students' struggles; but they later decided to not share that data with researchers as there are \say{cases when students interact with chat bots, they give personal information to chat bot} and \say{it does become very hairy} (B4).


Because of all these concerns, stewards scrutinize data requests \say{[doing] the best that we can} (S10). But they struggle to balance \say{security and functionality} (S10) since guidelines and policies are \say{too high level to be sometimes vague} (B4). The lack of clarity and a standard process to quantify privacy risks forces everyone to interpret threats differently and use different thresholds for how much risks they are willing to take. As S7 says \say{At the end of the day, the minute that we share the link [to data], it gets out in the world. And it has a potential downside that we have to factor into whether or not we like it or not. So that's really how we look at it. And we tend to work with the trusted partners and the most close-knit researchers [because of that].} This subjective judgment benefits some requesting parties while harming others. As S12 stated plainly that \say{there's a strong selection bias}. These subjective factors also make it challenging to create a standardized process as \say{everyone seems to want to do it a little bit different} (S6).

\concept{Data (type, amount, processing efforts).} 
Another equally important factor (mentioned by all stewards) was the data: its type, amount, and the level of effort that would require to process it before sharing. Stewards draw a hard line when ``too much'' data is requested, which is often associated with exploratory research. As S1 says \say{[researchers] come with a very exploratory perspective and they just say, ‘can I get everything?’ And I think that's probably, that might even be the number one rejection reason...we're never going to provide anybody with all the data}. 

This factor can be interpreted as an extension of data stewards' privacy concerns, since more data typically carries a greater risk. On the other side, researchers struggle to provide concrete requirements as research is inherently exploratory and, more commonly, due to the lack of a data dictionary they can review to understand what data is available (see~\S\ref{researcher-perception} for more discussions on this).  
Stewards acknowledged this lack of a data dictionary; e.g., S12 mentioned that their institution \say{[doesn't] have a data dictionary or documentation to provide upfront to researchers}. This creates a chicken-and-egg problem, as stewards need to \say{[understand] exactly what research is being performed, because that tells us what level of data they actually even need} (S1). S12 echoed by saying \say{They [researchers] also have to have a really solid research question. Can't be exploratory work.} 

Requests are also judged based on the data type or effort required to collect or process it. A project might request for data that is not (readily) available, as mentioned by seven stewards. S13 stated \say{getting a lot of requests that are about very particular populations where we don't normally collect those [information]. We don't bucket them [students] that way. So now we have got to get lists. Now we've got to create flags and new data polls to identify these students. And those are very customized data sets...those types of requests cost a lot of time because it's new. It's not we don't build our systems to incorporate them ... So a lot of those custom things related to grants and sometimes faculty research are unusual, you know, data requests.} 

If stewards do not want to fulfill a request due to privacy concerns or a need for high efforts, they might decline or, more commonly, stop responding to the researcher.
S13 put it plainly as \say{there's things we push all the way down and we hope they forget about it}. S11's institution, however, has started to be proactive by creating a data repository that they \say{would like it to be used more. I think one for it to be more widely known that that is something that researchers can use. We have found that researchers are unaware of the repository.}

\concept{Requester Type.}
Almost all ($n=15$, excluding S2, S8, and S10) data stewards mentioned that their decision is heavily influenced by who is asking for the data. They fall in three categories: researchers at the same institution, external researchers, and technology vendors and their affiliates.

Internal researchers, unsurprisingly, are more likely to get their requests accepted as they can directly and more frequently communicate with the stewards, and are considered ``safe'' from privacy and compliance perspectives. However, stewards still carefully review their research profile. For example, S12 looks into \say{a researcher's experience and publication record. prioritize work from folks who already have a PhD and have an institutional relationship} because they \say{did not have great experiences with student research projects on the quantitative side.} Likewise, S14 \say{[makes] sure that they [researchers] are kind of qualified to do the work that they're claiming to do, and we can trust that they're doing it well.}

External requests, on the other hand, are often denied. 
Such requests face skepticism, as S7 asks \say{why us? Why would people want to have that [data]}. Regulatory compliance plays a big role here as well, which HEIs have just started to figure out, as S1 mentioned,    
\say{When it comes to [external requests], there hasn't been much done with that right now. That's still pretty new because we're just really working to ensure that there are no legal issues.}
Stewards also worry that external researchers may not be held accountable if data is misused. Sometimes these concerns are partially mitigated if the requester's institution has an ethics review board, as S3 mentioned, \say{you can report them to their IRB. You can go to their IRB and say, PI X, Y, and Z broke this thing. You need to be affiliated with an institution that has an ethics board review process that we can tattle on.} 

Requests from vendors and third-party affiliates follow a different process where data stewards play a minor role. Typically, data-sharing agreements have already been created during the technology procurement process, which involves other units (e.g., IT) or personnel (e.g., legal advisors). 
Because of such existing relationships, contractual guardrails around data use and compliance, and the diffusion of liability by the involvement of other parties, stewards feel more comfortable collaborating with vendors. As S10 states \say{we have a couple of catch points, be it legal or contracts} and S5 says\say{We do expect them to meet their contractual obligations.} As part of the deal, vendors might offer a certain benefit that act as another strong motivator, S5 mentioned \say{how school is really expensive right now. And we can't afford to turn down a lot of vendors who are really, in many cases, just trying to further education and giving us incredibly cheap deals. But we have to be very wary because, of course, Are they also just wanting to slurp up all our student data?} 

However, stewards are wary about vendors who do not have an existing relationship or lack basic data handling safeguards. S3 discussed that they have had an uptick in startup companies that \say{haven't worked with human subjects before, so they might have not had any human subject training} they went on to say \say{who do you report them to? You know? They're not bound by any common rule}.
B2 recalled unpleasant experiences with some vendors who lacked technical capabilities \say{not a lot of vendors would use the the industry standard formatting for their data, which made things very complicated and difficult}. In sum, existing industry partners gets the highest priority, followed by institutional researchers; requests from external researchers are generally not approved.  

\concept{Institutional Factors.} 
Maintaining or enhancing institutional reputation is also a large factor in granting or denying data-sharing requests (mentioned by $n=14$ stewards, excluding S6, S8, B3, and B4). As S5 brought up this factor in the context of collaborating with technology vendors or third parties saying \say{what's the university reputation look like if we work with them in this context?}. It also is about how their institution would look in the news if information is leaked, S5 went along to say that \say{You know, we're in the news a lot. We're a tier one research institution. We'd like it to be positive}. 
Collaborations that may promote institutional reputation is highly prioritized by the leadership, creating an implicit pressure for the stewards to facilitate the process, even when the stewards may not necessarily agree with that, as S13 stated \say{its people making money off of our data. I just don't like it.}

Concerns over damaging institutional reputation, on the other hand, negatively impact collaborations. This is more common for collaborations with researchers, as they want to answer scientific questions (rather than building a product), and the findings may not put a positive light on the institution. As S3 mentioned, they are \say{looking at [requests] from an institutional standpoint, right? Like, do we want other people to know this [a research finding] about our institution?} Thus, critical or evaluative research may go mostly unsupported. 


\subsection{Researchers' experience with the process}\label{researcher-perception}




Here we report researchers' experiences in acquiring institutional data and what challenges they faced doing that.

\concept{Challenges in Request Initiation.}
All of our researchers were unaware of what the data acquisition process entails before they undertook it. Since different datasets are handled by different stewards, possibly with different requesting processes, which are often difficult to find, researchers had frustrating experiences even with starting request. B1 mentioned
\say{we just don’t know who to contact or where to go to request it. It’s not that there isn’t a process, it’s that there are so many processes that it’s really hard to find the right document to fill out.}

The drastic changes in the process across institutions creates further challenges as researchers need to spend time adapting to a new process. R1 had experience at multiple institutions, and when starting  in a new HEI, they felt uncertainty about getting access to data, saying \say{okay, this could be a different structure, this could be all different. So I don't know what to expect.}

\concept{Challenges during Request Processing.}
After initiating the request the evaluation process starts (as explained above) that is not transparent to the researchers. While they understand the need for scrutiny, they find it sometimes aggressive and lengthier than necessary. R1 stated that \say{it was like, I would say like, interrogation.} 
R3 shared, \say{the process is a little annoying. It's not annoying that they have to guarantee that privacy is maintained. It's not annoying that I have to guarantee that my research question makes sense and the data can answer it, but there's stuff about the process that are not those things that are kind of making it lengthier and more annoying than it could be… I do my best to avoid requesting this data if I can because of my experiences.} 
Others complained about how uncertain and non-transparent the process is, R1 said that \say{[people] keep telling me they are not really sure when the access was going to be given, but they just like keep our fingers crossed that... it will come soon.} The length of processing time varies extremely as well, for R3 they had the process vary from \say{Anywhere between two months and a year and a half.} 
Finally, stewards often want to see the research protocol being approved by an ethics board, which researchers find confusing as the dependency gets circular. R7 dealt with a situation where \say{The data steward office requested approval from IRB. So we need to present the IRB approval to the data steward office. However, the IRB would tell us that, okay, I actually need the data steward's approval first. So it seems like a very chicken and egg question.} 

As mentioned earlier, stewards want concrete research questions, but researchers struggle to provide that for two reasons. First, research is by nature exploratory and playing with the data is often a prerequisite to concretize research questions. Second, and a more commonly faced issue is the lack of a data dictionary that one can consult to understand what data is available and what might be useful for a given study. As R6 stated, in reference to datasets they want to access that are stored in an institutionally-managed server, \say{that there's not to my knowledge any significant documentation outside of the actual server itself.}. So they had to spend \say{two to three months to get like really comfortable with most of the operations of [my researcher job] I would still say I am nowhere close to like an expert on our institutional data systems}. On the other hand, researchers greatly appreciated when a data dictionary was available, as R7 said \say{we do have a data dictionary for all the [institution's] data schema. So that is a good starting point for us to identify research questions and then see what are the variables available.} Researchers also find data dictionaries useful for refining research questions. R3 said that \say{it seemed like we have all this data about students and it's really cool and we can answer all kinds of questions. But then looking at the actual data, it was less detailed than I imagined. So I had to kind of curate my research questions given what the data is, but not after the process of requesting it}. Notably, external researchers do not get access to such a server to figure out what data exists and what they might need, so the barrier to conduct research is higher for them. 


\concept{Mitigation Strategies.}
To navigate these challenges and get a favorable outcome, researchers try to build trust and connections with the stewards, which often does help. As B1 put it \say{now it's not as difficult. I know the right people.} 
R1 and R3 had a similar experience, R1 stating:
\say{I just asked my supervisor and there was this one person in our team who happened to know who we should talk to and he kind of had limited access to the data. So he pretty much escorted [the request] all the way. And I still don't know who gave me approval or who I should have talked to if I had any questions.}
Other researchers have started to learn to \say{speak the language of people who are worried about how, what might happen} (R2). Building these channels also facilitate communicating research goals, as R3 described \say{in research, when we design something for people, they don't always get our intentions with it and it's not always, it sometimes requires several iterations} to reach an understanding.

\subsection{Data access process and subsequent stewardship by researchers}
\label{dataaccess}
Once a request is approved, researchers either receive a copy of the data, or less commonly, remotely access the data stored in a secured server. But before that, data typically goes through some anonymization steps.

\subsubsection{Data anonymization}
\label{pre-processing}
Eleven stewards mentioned that they definitely pre-process data to anonymize it. Ten of them have a support team facilitating that step, but many ($n=6$) are also part of that team where they either directly take part in the process or provide guidance. 

The pre-processing team generally works independently without much support or guidance from the HEI leadership, despite many of them lacking background knowledge in data privacy mechanisms. S8 stated that \say{there's not a lot of oversight into how [we anonymize], I guess the university just trusts us to do this correctly}. This trust seems to have originated from an underestimation of the complexity of this process. S8 continued expressing their frustration: 
\say{a lot of people [in the leadership], they don't understand [anonymization]. And they [say] just anonymize it. Okay, well, you know, you could get a master's degree or a PhD on this subject, right? It's something that's very in-depth...I would like to do a lot of things, but because it's, we don't really have the resources and there's not like a formal body here... but we would love to have like a formal group to do the differential privacy, the prefix preserving, anonymous, I mean, all of these things that, again, the devil's in the details of those things.} S1 echoed these frustrations and expressed worries about making errors, saying \say{there's always going to be error at some point in time}. Such errors have led to data leaks that we report in~\S\ref{sec:maintenance}.

The lack of expertise in privacy mechanisms inevitably prolongs this step, all while stewards working under time pressure 
that prevents them doing an in-depth analysis to find the best anonymization technique appropriate for the data being handled. 
As S10 put it, \say{we have to go very fast. And my concern is that we may miss something}. This time pressure was created both by an increase in reporting requirements and a push from the leadership to support research collaborations. S3 stated \say{We're trying to work through a lot. Every time I think I know my path, I come up with a one-off where I'm like, what am I going to do with this? Just tell them no? I think I need to. That's kind of where we're at. But I don't want [the office of research] leadership saying I'm not supporting research.}



\subsubsection{Subsequent stewardship of data by researchers}\label{sec:maintenance}
 
Once data is shared with the researchers, they become the stewards. Researchers understand that being able to work with this data is a privilege and take the stewardship responsibility seriously. Moreover, privacy protective activities can become a necessity as the shared data often is not properly pre-processed. For example, R1 mentioned that they received data with extra sensitive information that they did not ask for, saying \say{[I] see student name and like their student ID. I didn't do anything with that… but I don't think I needed that.} R6 expressed concerns for having access to the full database,
\say{My biggest concern is through my connection to the warehouse, like we have access to a ton of student information. So I mean, basically anything that a student has [given] access to the institution.} As R6 collaborates with external researchers, they generate another copy of the data to share with the collaborators and 
\say{it's never generated with [sensitive] information.}


There were other cases where data was inadequately anonymized, and researchers had to implement their own methods to handle it. Researchers applied various techniques to achieve that goal. For example, R2, B4, and R6 mentioned replacing names and university ID numbers with \say{hashed IDs that are connectable but not identifying} (R2). Another common technique is to apply k-anonymity, researchers would double check if it was done properly, 
as R3 mentions \say{there isn't like a smaller than five group of students based on the combination of variables…it's also my responsibility when I receive the data [to check].} 
 
Echoing data stewards, researchers noted the non-standardized, difficult, and error prone process that is in place. It is a hard balance to make \say{between the scrutiny that's required of guaranteeing students' privacy and the risks involved in the sharing of all this data...there are flaws that are both making the process lengthy and not very friendly because of required scrutiny, but also some lacking measures that guarantee student safety sometimes} (R3). R7 highlighted the need for \say{involving more experts in the privacy field… they are doing differential privacy related work, if we could have those experts chiming in instead of having us who are non-experts talking about [what] we think would be safe.}




\section{Discussion}
\label{discussion}
We first present the explanatory theory we constructed, grounded in our data, codes, memos, and categories. Then, we discuss the implications and provide recommendations.

\vspace{3mm}
\begin{minipage}{.9\linewidth}
\underline{\textbf{Grounded theory}}. 
\textit{Data stewards generally support research activities, but there is no standardized process to carry those out. The process to initiate a collaboration request is heteregoneous and often invisible or difficult to follow by academic researchers. In evaluating requests, stewards place privacy, compliance, and liability concerns at the forefront. But they lack necessary skills or resources to systematically conduct a comprehensive privacy risk assessment. Thus, they mostly rely on a narrow definition of privacy that focuses on preventing data breaches either by denying access or having contractual agreements or trust-relationships in place. Institutions lack data dictionaries, which prevents researchers from concretizing research goals and stewards from properly responding to data requests. Stewards also favor low-risk collaborations that may boost institutional reputation or provide other benefits. This status quo works against researchers, and the lengthy process and associated uncertainty discourages them to continue this line of research. On the other hand, industry collaborations see greater success due to existing contracts and trust relationships, their focus on products rather than exploratory, and sometimes critical, research, and their ability to reciprocate. Regardless of who is the requester, upon approval, the data-sharing process lacks adequate guardrails, and leaves the possibility of privacy and compliance violations open. 
}
\end{minipage}

\smallskip
The theory supports the claim, made by many prior studies~\cite{edtech-pets22, abbott2020gatekeepers, dietzeEditorialDatasetsLearning-2016, kittoMoreReplicableContent-2023}, that research on learning and on even institutional privacy and security is hindered due to a lack of data. 
It explains why that is the case: stewards lack concrete guidance from regulations and HEI leadership; they also lack expertise in privacy concepts and mechanisms, and trainings to acquire that. Thus, they struggle to fully comprehend the threat landscape, and do not feel confident in their ability to mitigate risks. With this uncertainty, to protect themselves and their institutions from liability, stewards act conservatively. The theory also explains why HEI-industry partnerships are more commonly found~\cite{mtx_virginia,ip2024rise, sins-omission, kelso2024trust}. Industry collaboration comes with contractual safeguards and reputational benefits, and involves other units (e.g., IT and procurement) that diffuses the liability. 

We emphasize that these findings on how stewards evaluate collaboration requests and the hurdles they face in ensuring data privacy were derived based on codes from almost all participants. This
suggests that the identified challenges were not isolated within our sample. Although this qualitative study cannot establish how prevalent these practices are across all U.S. higher education institutions, the recurrence of these themes across participants and institutions suggests that the explanatory theory may be relevant to other institutions with similar data governance structures and data-sharing practices. Further research across a broader range of institutions is needed to assess how widely the theory applies.

\subsection{Implications}\label{sec:implications}

\noindent \textbf{Free from liability but not from privacy risks and ethical implications.} 
Contracts are reactive measures; they may help allocate liability after a privacy incident but may not prevent it. Many high profile incidents indicate that contracts failed to compel technology developers to proactively take adequate privacy measures~\cite{Maruf2026CanvasHack,us-schools-data-breach,chavan2025anatomy}; others suggest an outright violation of the terms~\cite{Piazza,:2009:misclosure1}. Contracts were found to be tilted toward technology vendors' demands and supported their unrestricted use of data~\cite{sins-omission, kelso2024trust}, raising severe ethical concerns~\cite{zeide_learner_2018, open-data-grey-data}. Finally, the reliance on contracts was accompanied by weak privacy measures (e.g., inadequate anonymization or improper slicing of data) that may further increase the risk surface. 

\smallskip
\noindent\textbf{Non-breach privacy events and the inference economy.} 
Current data governance equates privacy to \textit{access control}, i.e.,  preventing \textit{unauthorized} access to data. However, as recent privacy frameworks explain~\cite{soloveDataWhatDataDoes2024, citron2022privacyharms, gajavalliWhatsPrivacyGood-2025}, privacy harms are varied and many originate from monetizing or otherwise misusing data by the \textit{authorized} parties. Fine-grained behavioral data can reveal intimate details, including demographics, psychological traits, medical condition, emotional states, and religious and political viewpoints~\cite{edtech-pets22, kosinskiPrivateTraitsAttributes-2013, saeterosTextSpeaksLouder-2025, hartel_linkedin_2024, sukeiPredictingEmotionalStates-2021}, and HEIs are experimenting with large language models (LLM) through industry partnerships~\cite{idris2024revolutionizing}. These developments raise two new risks: (\underline{a})~a struggling student might treat LLMs as a receptive assistant and reveal intimate details, all in unstructured text format that is harder to sanitize (as one interviewer reveals), and (\underline{b})~LLMs have demonstrated high capacity to learn sensitive details from ``benign'' messages~\cite{staabMemorizationViolatingPrivacy-2024}. All these raises concerns about what Garfinkel and Theofanos~\cite{garfinkel_non-breach} termed ``non-breach privacy events,'' where one can learn information not intended for them from data they have access to. Learning as much as possible about data subjects can be profitable in the ``inference economy''~\cite{solow-niedermanInferenceEconomy}. This is particularly worrying as education technology vendors, like any other private business, operate with a single-focused mindset on maximizing return~\cite{hamiltonPrivateSidePublic-2022, zeide_learner_2018}, with business and data-sharing agreements with other private entities, including potential future employers of the data subjects~\cite{zeide_learner_2018, the_case_of_canvas}. This raises concerns about privacy harms beyond unauthorized access, such as profiling and discrimination~\cite{citron2022privacyharms, gajavalliWhatsPrivacyGood-2025, zeide_learner_2018}. In addition, such misuse of data is, arguably, harder to detect, compared to direct selling or otherwise monetizing data, which education technology vendors get regularly accused of doing~\cite{student-data-broker, student-data-sold, google-classroom-lawsuit, student-are-product}. Thus, we argue that the narrow scope of privacy protection falls short in protecting privacy.


\smallskip
\noindent\textbf{Lack of academic research degrades privacy and security.}
Ironically, privacy concerns hinder research that could improve data privacy and institutional security. Research on institutional data has investigated data minimization for privacy~\cite{edtech-pets22}, bias~\cite{la-protected-attribute} and reliability~\cite{la-robustness} in predictions, differential privacy mechanisms~\cite{la-dp}, and synthetic data for learning analytics~\cite{la-synthetic-data}; on the security side, studies investigated password strength~\cite{mazurek2013measuring}, two-factor authentication~\cite{2fa-attitude,reynolds2020empirical}, phishing training~\cite{ho2025understanding}, among others. Still, such studies are infrequent and mostly based on old datasets. As privacy researchers, we fully appreciate the concerns around data sharing and applaud the efforts stewards spend to ensure privacy; but we note the asymmetry in data access support for development versus research. The evidence suggests that industry partnerships creates equal, if not more, privacy risks, especially when the contract terms are dictated by vendor interests (as they often do~\cite{kelso2024trust, sins-omission}) and privacy mechanisms are inadequately implemented before sharing data (as we surface). 

\subsection{Recommendations} 


We provide several research directions for the privacy and security community, and recommendations for governance teams and HEI leadership; we hope they will contribute to improving meaningful privacy in the context of institutional data sharing.

\smallskip
\noindent\textbf{Translating policy to privacy requirements.}
Data stewards face a major barrier in translating legal or policy statements into concrete privacy requirements, and mechanisms that fulfill those requirements. This is not surprising; laws are written to be abstract that require contextual interpretation. To translate policy into requirements, we suggest HEI leadership to bring in more expertise at the intersection of law and computer science, in the form of a team member, collaborator, or a training program. The S\&P research community could contribute to bridge policy and mechanism in this context; recent works have advanced computational mechanisms for specific GDPR clauses like \textit{singling out} and \textit{right to be forgotten}~\cite{cohenFormalizingGDPRsNotion2020, sunFaultsPitfallsImplementing2026}; we invite the community to pay similar attention to US laws.

\smallskip
\noindent\textbf{Develop comprehensive privacy threat taxonomies.}
To date, HEI leadership conceptualize privacy with a vocabulary borrowed from security and compliance requirements (e.g., access control), as exemplified by the exclusive focus on assessments like HECVAT and SOC2 during technology acquisition~\cite{kelso2024trust}. This has been shown to be true even for privacy frameworks like the one from NIST~\cite{landisMitigatingInferenceRisksNIST2024} that is widely followed across organizations. This study shows how this mindset limits stewards' risk assessments. Fortunately, we find that stewards intuitively understand how shared data can reveal much more than intended. But they lack a taxonomy to model the threats from inference and tools to assess their risks. We suggest future works to extend privacy frameworks (e.g.,~\cite{landisMitigatingInferenceRisksNIST2024}) to include inference and using threat taxonomies like the MITRE PANOPTIC~\cite{panoptic1} (which is especially suitable here as it focuses on harms from ``non-breach privacy events'') part of privacy assessments at HEI data governance. 

\smallskip
\noindent \textbf{Design contextual and usable risk assessment tools.} 
Taxonomies and frameworks form half of the solution, the other half is usable and practical tools to use them in risk assessments. Privacy risks, especially the ones from inference, are necessarily context-specific (e.g., depends on relevant laws, datasets, data subjects, etc.); thus, threat modeling tools need to be specific to the domain~\cite{grosseMorePracticalThreat-2024}. Future research could develop usable risk assessment tools that encompass a comprehensive threat taxonomy relevant to this context, grounded on the practical needs of the stewards, and can be integrated to the existing governance workflow; such tools have seen success in other domains (e.g.,~\cite{carmichaelAIHealthSocial-2024}).

\smallskip
\noindent\textbf{Privacy-enhanced ways to share data through expert collaboration.}
HEI leadership should facilitate collaborations with privacy experts to not only address some of the current pain points of stewards (e.g., proper data anonymization) but also develop a more holistic approach to share data in a privacy-preserving way. For example, not all R\&D initiatives may require raw or original data; aggregated statistics (using differential privacy or DP), locally perturbed noisy version of the data (e.g., using local DP or a transformation of the encoded version~\cite{edtech-pets22}), or a synthetic version of the raw data may suffice while providing privacy guarantees. Several stewards expressed a desire to incorporate these mechanisms and many HEIs have in-house experts in these domains, making such collaboration low effort.

\smallskip
\noindent \textbf{Data dictionary and cross-team communication}
We find that stewards operate in silos, which is unsurprising given the autonomous nature of HEI units like departments and schools in the US. However, some collaborative efforts to build a common data dictionary can alleviate many of the issues we identified. It will help prevent inappropriate data slicing that causes data leaks, and allow stewards to focus on applying proper privacy mechanisms rather than wasting time to understand and prepare data slices. An institutional data dictionary can even help maintain a shared repository of privacy-enhanced versions of datasets (such as noisy or synthetic versions) that can be reused or even made public to facilitate R\&D. Different governance teams within an HEI should collaborate to create a standard process for evaluating and mitigating privacy risks.

\subsection{Limitations}
Some limitations need to be kept in mind while interpreting our results. First, since all participants work in the US, results may not fully translate to other countries that differ in legal and cultural aspects. 
Second, answering our questions required participants to reveal institutional and personal practices, which may evoke reservation on their part. Answers may have also suffered from a social desirability bias. To mitigate both, we clarified during interviews that our goal is to learn the current process without judgment and provide recommendations to improve it. We also explained our own experience of working with data stewards to build rapport and encourage candid responses. Third, since we are privacy researchers, interview questions may have disproportionately focused on this aspect and overlooked other important ones. Lastly and perhaps most importantly, our own experience of working with data stewards and as a data steward may have biased our interpretation of the data. While, we note that the GT variant we used for analysis allow for such subjective interpretation, we also exercised utmost caution not to misrepresent the data. Furthermore, we shared the manuscript with our participants and asked for feedback, including if any of their comments were mis-interpreted or misrepresented.
\section{Conclusion}
This paper investigated the privacy aspects of institutional data sharing. We find that, despite a lot of enthusiasm, R\&D initiatives hit major barriers due to privacy and compliance concerns. However, the current mechanisms to protect privacy fall short of providing meaningful privacy protection. Based on these findings, we provide concrete recommendations to improve privacy assessments and protection mechanisms. We conclude by stating that the current governance process needs to be replaced by mechanisms that provide meaningful privacy for technology to be developed and deployed based on scientific understandings rather than market forces.

\appendix
\label{appendix}
\section{Data Steward Questionnaire}
\label{DSQuestions}
The following two questions were emailed before the interview:
\begin{enumerate}
    \item Could you please describe your current role and how long you have been in this position?
    \item  Have you had personal experience of reviewing data access requests and making a decision? If yes, could you share one or two examples, explain the data that was requested, who requested it, the review process, and the outcome? 
\end{enumerate}
Following questions were asked during the interview. Compounded questions were written for brevity.
\begin{enumerate}
    \item \textbf{Institutional role, training, privacy mental model}\\\\
    Could you outline the various roles and titles that comprise your data steward team (e.g., privacy officers, compliance leads, data managers, etc.)?
    \item Is there any training process for data governance team members?
    \item How would you define data privacy in general? (What does privacy mean to you?)\\\\
   \textbf{ Data Access Requests}\\
   \item Does your institution have guidelines to govern public or private data requests? For example, for research, which can come from external or internal teams of researchers, industry/startup partnership to develop or enhance products. 
   \item What types of research data (enrollment numbers,  instructional data, financial aid details, etc) are most frequently requested to access? Who are the most common requesters and why? 
   \item Have you noticed any increase/decrease or other patterns in institutional data access requests recently? \\\\
   \textbf{Review Process}\\
   \item What’s the institutional procedure to review institutional data access requests? (\textit{Among the follow-up questions, b--h were added after the first seventeen interviews, when the primary factors considered during evaluation appeared to have saturated)}. 
    \begin{enumerate}
        \item What are the key factors that are considered during the review period?
        \item How much does privacy or compliance concerns shape your decision?
        \item How do you conduct privacy risk assessment? 
        \item What challenges do you face in conducting risk assessment?
        \item How much does trust on the requester impact the decision? What factors indicate trustworthiness? Do they differ between industry and researchers?
        \item How much does the research objective/questions or product type impact your decision?
        \item Does it matter if the data subjects include students?
        \item How much does the anticipated time and resource commitment to fulfill a request impact your decision?
        \item What supports, either procedural, technological, or other types, you wish to have in this process (particularly risk assessment)?
    \end{enumerate}
    \item Does the procedure vary depending on the requester: internal/external research team, private entities including a technology vendor? If yes, how?
    \begin{enumerate}
        \item Are there additional considerations if the requester is an external entity (researcher)? What if the requester is a technology vendor/partner startup?
    \end{enumerate}
    \item In your experience, how well the institutional procedure for review can be put into practice? Are there any barriers to follow? Alternatively, would you like to revise any aspect of the procedure if you could?
    
    \item Are certain types of projects more likely to get supported for reasons other than privacy issues (such as research goal/questions, potential for funding, possible findings and how they might portray the institution, whether the research may surface security/privacy vulnerabilities)?\\\\
    \textbf{Data Transfer Process}\\
    \item If approved, how does the requester get access to the data? 
    \item If they get a copy of the data,  does the data go through any pre-processing step before it is shared?\\\\
    \textbf{Privacy Threats and Precautions}\\
    \item In your opinion, what are some of the main privacy risks associated with such access of institutional data? Do they vary depending on the requester?
    \item How are these threats mitigated when data is shared? 
    \item Has it ever occurred that some data was generated (by some institutional tool like chat app or discussion board) that was supposed to be used for research but the data was too sensitive to make use of it?\\\\
    \textbf{Data Governance Framework}\\
    \item Does your institute have a data governance framework that guides how institutional data is collected, stored, and maintained, and how that data can be used, for what purpose, by whom?
    \begin{enumerate}
        \item If yes, how is data governance organized and implemented within your institution? For example, is it structured through a centralized Data Governance Committee or distributed across schools/departments?
        \item What teams have been created to help data governance at your institution?

    \end{enumerate}
\end{enumerate}

\section{Pre-processing and Anonymization Questions}
Compounded questions were written for brevity.

\begin{enumerate}
    \item What are the typical ways requesters get access to data (e.g., providing them copy, providing them access to locally/cloud hosted data, etc.)?
    \item Are there any pre-processing steps before they can get access? 
    \begin{enumerate}
        \item What are they? 
        \item Are there institutional guidelines that must be followed during these pre-processing steps? 
        \item Do these steps depend on the type of the data or requester? If yes, how?
        \item What types of data do you most often work with?
        \item What are the key factors that are considered during this process?

    \end{enumerate}
    \item Do these preprocessing steps include privacy mechanisms, such as anonymization?
    \begin{enumerate}
        \item What are the common procedures or tools you use for that?
        \item What difficulties do you face doing that?
        \item What tools/process/techniques do you wish existed to help with this process?
    \end{enumerate}

    \item Have you noticed any increase/decrease or other patterns in institutional data requests? How has that affected the work you do?
    \item In your opinion, what is the most important aspect of anonymizing these data sets?

\end{enumerate}

\section{Researcher Questionnaire}
\label{RQuestions}
The following two questions were emailed before the interview:
\begin{enumerate}
    \item Could you please describe your current role and how long you have been in this position? What is your research focus?
    \item  Have you had personal experience of requesting data access from HEIs? If yes, could you share one or two examples, explain the data that was requested, the review process, and the outcome? 
\end{enumerate}

\smallskip
The following questions were asked during the interview. Compounded questions were written for brevity.
\begin{enumerate}
    
    \item \textbf{Data access requests}\\
    What types of research data do you usually request? For what purposes?
    \item What was the process for getting access to that data? What challenges did you face, if any?
    \begin{enumerate}
        \item Would you like to revise any aspect of the procedure if you could?
        \item What types of procedural or technical support would you like to get? 
    \end{enumerate}
    \item What are the goals of the projects that you acquired data for? Research questions?
    \item Did you have to change the types of data you requested as part of negotiation with the data owner/provider?
    \item Did you have to change the research goal/questions as part of negotiation with the data owner/provider?
    \item In your experience, what projects are more likely to be approved by data stewards?
    \item How do you define privacy?
    \\\\
    \textbf{Data Transfer and Management}\\
    \item If an HEI approves your request, how do you get access to the data? 
    \item How data is stored and used? Who could access the data? Who is responsible for maintaining  and ensuring proper access control and use of the data.
    \item If sponsors or journal editors want you to make data public, how do you handle that?
    \item What is the typical retention period? How data is deleted after that period?
    \item Have you ever faced issues with meeting data publication requirements as part of a research project/paper from the funding agency or journals/conferences?  
    \item Have you ever changed a institution and wanted to continue using research data in your previous place ?\\\\
    \textbf{Non-institutional Data}
    \item Do you have similar experience in the industry? That is, did you request/use data from a private entity (that could be your employer at that time)? Was that process similar or different from HEI? How? 
    \item In your experience, what projects are more likely to be approved by data stewards? In industry and in HEI?\\\\
    \textbf{Privacy threats and precautions}
    \item In your opinion, what are some of the main privacy risks associated with such access of institutional data? Do they vary depending on the data? Have you ever faced any such threats?
    \item How are these threats addressed when you get the data?

\end{enumerate}

\section{Invitation text and Codebook}
\label{sec:invitation}
\say{We are investigating data stewardship at higher education institutions and how researchers experience the data access process. We want to identify hurdles (such as lack of a tool) that you face so that future research can mitigate them.
If your role involves data stewardship and  governance, helping with providing access to data (e.g., preprocessing/anonymization) or have experience with researching with institutional data, we invite you to a remote (through Zoom) interview. During the interview, we will discuss the data request handling process, institutional policy about data-sharing for research, and maintaining research data, and how new tools or mechanisms can help with that process. The interview protocol has been approved by [redacted] and is expected to take approximately 60 minutes of your time.
Your time is invaluable; a token of appreciation, we provide a \$50 USD gift card. Your privacy is important, and care will be taken to ensure the confidentiality of your identity across the research process.}

\textbf{Link to codebook}: \url{https://doi.org/10.5281/zenodo.20636681}


\begin{thebibliography}{100}

\bibitem{datafication-HE}
Ben Williamson, Sian Bayne, and Suellen Shay.
\newblock The datafication of teaching in {Higher} {Education}: critical issues and perspectives.
\newblock {\em Teaching in Higher Education}, 25(4):351--365, May 2020.
\newblock \_eprint: https://doi.org/10.1080/13562517.2020.1748811.

\bibitem{kelso2024trust}
Easton Kelso, Ananta Soneji, Sazzadur Rahaman, Yan Shoshitaishvili, and Rakibul Hasan.
\newblock Trust, because you can't verify: Privacy and security hurdles in education technology acquisition practices.
\newblock In {\em Proceedings of the 2024 on ACM SIGSAC Conference on Computer and Communications Security}, pages 1656--1670, 2024.

\bibitem{DDDM}
Vanderbilt Peabody~College Admissions.
\newblock Data-driven decision-making in education: Trends shaping the future.
\newblock \url{https://blog.peabody.vanderbilt.edu/the-peabody-blog/data-driven-decision-making-in-education-trends-shaping-the-future}, 2026.

\bibitem{analytics_improve}
University of~Kansas.
\newblock Data-driven education: How analytics improve student outcomes.
\newblock \url{https://educationonline.ku.edu/community/data-driven-analytics-in-education}, 2026.

\bibitem{jointStatement}
EDUCAUSE Association~for Institutional~Research, the National Association~of College, and University~Business Officers.
\newblock The joint statement on analytics.
\newblock \url{https://www.airweb.org/docs/default-source/cwa/joint-statement-on-analytics.pdf?sfvrsn=c942b393_1}, 2022.

\bibitem{ASULearning}
Arizona~State University.
\newblock Learning@scale.
\newblock \url{https://learningatscale.asu.edu/}, 2026.

\bibitem{UMICH}
University of~Michigan.
\newblock Online learning.
\newblock \url{https://ai.umich.edu/our-work/online-learning/}, 2026.

\bibitem{DataForTect}
Jeffery Young.
\newblock How tech companies are selling colleges on mass data collection.
\newblock \url{https://www.edsurge.com/news/2019-10-18-how-tech-companies-are-selling-colleges-on-mass-data-collection}, 2019.

\bibitem{canvas-la}
Instructure.
\newblock {Data insights for student success.}
\newblock \url{https://www.instructure.com/highereducation/solutions/data-analytics}, 2024.

\bibitem{ASUAI}
Arizona~State University.
\newblock Createai platform.
\newblock \url{https://ai.asu.edu/create-ai-platform-product-release-notes}, 2026.

\bibitem{USI}
Irvine University~of California.
\newblock Uci zotgpt.
\newblock \url{https://zotgpt.uci.edu/}, 2026.

\bibitem{open-data-grey-data}
Christine~L. Borgman.
\newblock Open data, grey data, and stewardship: {Universities} at the privacy frontier.
\newblock {\em Berkeley Technology Law Journal}, 33(2):365--412, 2018.

\bibitem{kosinskiPrivateTraitsAttributes-2013}
Michal Kosinski, David Stillwell, and Thore Graepel.
\newblock Private traits and attributes are predictable from digital records of human behavior.
\newblock {\em Proceedings of the National Academy of Sciences}, 110(15):5802--5805, April 2013.

\bibitem{saeterosTextSpeaksLouder-2025}
David Saeteros, David Gallardo-Pujol, and Daniel Ortiz-Martínez.
\newblock Text speaks louder: {Insights} into personality from natural language processing.
\newblock {\em PLOS ONE}, 20(6):e0323096, June 2025.

\bibitem{sukeiPredictingEmotionalStates-2021}
Emese Sükei, Agnes Norbury, M.~Mercedes Perez-Rodriguez, Pablo~M. Olmos, and Antonio Artés.
\newblock Predicting {Emotional} {States} {Using} {Behavioral} {Markers} {Derived} {From} {Passively} {Sensed} {Data}: {Data}-{Driven} {Machine} {Learning} {Approach}.
\newblock {\em JMIR mHealth and uHealth}, 9(3):e24465, March 2021.
\newblock Company: JMIR mHealth and uHealth Distributor: JMIR mHealth and uHealth Institution: JMIR mHealth and uHealth Label: JMIR mHealth and uHealth.

\bibitem{staabLargeLanguageModels-2025}
Robin Staab, Mark Vero, Mislav Balunović, and Martin Vechev.
\newblock Large {Language} {Models} are {Advanced} {Anonymizers}, February 2025.
\newblock arXiv:2402.13846 [cs].

\bibitem{edtech-pets22}
Rakibul Hasan and Mario Fritz.
\newblock Understanding {Utility} and {Privacy} of {Demographic} {Data} in {Education} {Technology} by {Causal} {Analysis} and {Adversarial}-{Censoring}.
\newblock {\em Proceedings on Privacy Enhancing Technologies}, 2022(2):245--262, April 2022.

\bibitem{jimCurrentStateDataGovernance2018}
Cary~K. Jim and Hsia-Ching Chang.
\newblock The current state of data governance in higher education.
\newblock {\em Proceedings of the Association for Information Science and Technology}, 55(1):198--206, 2018.
\newblock \_eprint: https://onlinelibrary.wiley.com/doi/pdf/10.1002/pra2.2018.14505501022.

\bibitem{abbott2020gatekeepers}
Heather Abbott.
\newblock {\em Gatekeepers of Student Data: A Comparative Case Study of Requests for Student Data at Decentralized Research Universities}.
\newblock PhD thesis, Northeastern University, 2020.

\bibitem{martius_out_2025}
Florin Martius, Luisa Jansen, Lukas Struck, Arthi Arumugam, Lisa Geierhaas, Anna-Marie Ortloff, Matthew Smith, and Christian Tiefenau.
\newblock Out of {Sight}, {Out} of {Mind}? {Exploring} {Data} {Protection} {Practices} for {Personal} {Data} in {Usable} {Security} \& {Privacy} {Studies}.
\newblock In {\em Proceedings of the 2025 {CHI} {Conference} on {Human} {Factors} in {Computing} {Systems}}, {CHI} '25, pages 1--16, New York, NY, USA, April 2025. Association for Computing Machinery.

\bibitem{strauss1987qualitative}
Anselm~L Strauss.
\newblock {\em Qualitative analysis for social scientists}.
\newblock Cambridge university press, 1987.

\bibitem{sins-omission}
Britt Paris, Rebecca Reynolds, and Catherine McGowan.
\newblock Sins of omission: {Critical} informatics perspectives on privacy in {E}‐{Learning} systems in higher education.
\newblock 73(5):708--725, April 2022.
\newblock Number of pages: 18 Place: USA tex.issue\_date: May 2022.

\bibitem{llebot2023institutional}
Clara Llebot and Diana~J Castillo.
\newblock Are institutional research data policies in the us supporting the fair principles? a content analysis.
\newblock {\em Journal of eScience Librarianship}, 12(1), 2023.

\bibitem{schmit2021us}
Cason Schmit, Theodoros Giannouchos, Mahin Ramezani, Qi~Zheng, Michael~A Morrisey, and Hye-Chung Kum.
\newblock Us privacy laws go against public preferences and impede public health and research: survey study.
\newblock {\em Journal of medical internet research}, 23(7):e25266, 2021.

\bibitem{ferpaLaw}
{US Department of Education}.
\newblock {Family Educational Rights and Privacy Act (FERPA)}.
\newblock 2011.

\bibitem{hipaa}
Center for Disease~Control and Prevention.
\newblock Health insurance portability and accountability act.
\newblock \url{https://www.cdc.gov/phlp/php/resources/health-insurance-portability-and-accountability-act-of-1996-hipaa.html}, 2024.

\bibitem{pepper2024gramm}
Dan Pepper, Susan~Linda Ross, Elyssa Diamond, and Norton Rose~Fulbright US.
\newblock Gramm-leach-bliley act (glba) privacy \& data security.
\newblock \url{https://www.nortonrosefulbright.com/content/dam/nrf-eds/media-library/files/nrf/nrfweb/knowledge-pdfs/glba-cybersecurity-governance-materials/gramm-leach-bliley-act-glba-privacy-data-security.pdf}, 2024.

\bibitem{educationIRGuidelines}
Department of~Education.
\newblock Ed guidance on engagement of institutions in research.
\newblock \url{https://www.ed.gov/grants-and-programs/manage-your-grant/protection-of-human-subjects-research/ed-guidance-on-engagement-of-institutions-in-research}, 2025.

\bibitem{ccpa1}
California~Department of~Justice.
\newblock California {Consumer} {Privacy} {Act} ({CCPA}) {\textbar} {State} of {California} - {Department} of {Justice} - {Office} of the {Attorney} {General}, 2018.

\bibitem{NIST-PF}
National~Institute of~Standards and Technology.
\newblock Nist privacy framework.
\newblock \url{https://www.nist.gov/privacy-framework/privacy-framework}, 2020.

\bibitem{johan2019university}
Monika~Evelin Johan, Moh~Fahrur Rizqon, and Ir~Jarot~S Suroso.
\newblock University information system security risk assessment using nist 800-30.
\newblock {\em International Journal of Recent Technology and Engineering}, 8(3):8380--8385, 2019.

\bibitem{national2020security}
National~Institute of~Standards and Technology.
\newblock Security and privacy controls for information systems and organizations.
\newblock {\em Special Publication SP 800-53}, 2020.

\bibitem{borgmanDataBlindUniversities2022}
Christine~L Borgman and Amy Brand.
\newblock Data blind: {Universities} lag in capturing and exploiting data.
\newblock {\em Science}, 378(6626):1278--1281, 2022.

\bibitem{webberBigDataCampus2020}
Karen~L Webber and Henry~Y Zheng.
\newblock {\em Big data on campus: {Data} analytics and decision making in higher education}.
\newblock Johns Hopkins University Press, 2020.

\bibitem{weberOneSizeDoes2009}
Kristin Weber, Boris Otto, and Hubert Österle.
\newblock One size does not fit all—a contingency approach to data governance.
\newblock {\em Journal of Data and Information Quality (JDIQ)}, 1(1):1--27, 2009.

\bibitem{guo_qualitative_2024}
Wentao Guo, Aditya Kishore, Adam~J. Aviv, and Michelle~L. Mazurek.
\newblock A {Qualitative} {Analysis} of {Practical} {De}-{Identification} {Guides}.
\newblock In {\em Proceedings of the 2024 on {ACM} {SIGSAC} {Conference} on {Computer} and {Communications} {Security}}, {CCS} '24, pages 1611--1625, New York, NY, USA, December 2024. Association for Computing Machinery.

\bibitem{huh-yooItsWildWild-2020}
Jina Huh-Yoo and Emilee Rader.
\newblock It's the {Wild}, {Wild} {West}: {Lessons} {Learned} {From} {IRB} {Members}' {Risk} {Perceptions} {Toward} {Digital} {Research} {Data}.
\newblock {\em Proc. ACM Hum.-Comput. Interact.}, 4(CSCW1):59:1--59:22, May 2020.

\bibitem{chun2019grounded}
Ylona Chun~Tie, Melanie Birks, and Karen Francis.
\newblock Grounded theory research: A design framework for novice researchers.
\newblock {\em SAGE open medicine}, 7:2050312118822927, 2019.

\bibitem{glaser2017discovery}
Barney Glaser and Anselm Strauss.
\newblock {\em Discovery of grounded theory: Strategies for qualitative research}.
\newblock Routledge, 2017.

\bibitem{stol2016grounded}
Klaas-Jan Stol, Paul Ralph, and Brian Fitzgerald.
\newblock Grounded theory in software engineering research: a critical review and guidelines.
\newblock In {\em Proceedings of the 38th International conference on software engineering}, pages 120--131, 2016.

\bibitem{ortloffDifferentResearchersDifferent2023}
Anna-Marie Ortloff, Matthias Fassl, Alexander Ponticello, Florin Martius, Anne Mertens, Katharina Krombholz, and Matthew Smith.
\newblock Different {Researchers}, {Different} {Results}? {Analyzing} the {Influence} of {Researcher} {Experience} and {Data} {Type} {During} {Qualitative} {Analysis} of an {Interview} and {Survey} {Study} on {Security} {Advice}.
\newblock In {\em Proceedings of the 2023 {CHI} {Conference} on {Human} {Factors} in {Computing} {Systems}}, {CHI} '23, pages 1--21, New York, NY, USA, April 2023. Association for Computing Machinery.

\bibitem{sannonPrivacyResearchMarginalized2022}
Shruti Sannon and Andrea Forte.
\newblock Privacy {Research} with {Marginalized} {Groups}: {What} {We} {Know}, {What}'s {Needed}, and {What}'s {Next}.
\newblock {\em Proc. ACM Hum.-Comput. Interact.}, 6(CSCW2):455:1--455:33, November 2022.

\bibitem{chatterjeeItShouldntBe2026}
Priyasha Chatterjee, Smirity Kaushik, Karola Marky, and Yixin Zou.
\newblock It {Shouldn}'t {Be} {This} {Difficult}: {Researcher} {Perspectives} on {Diversity} and {Inclusion} in {Usable} {Privacy} and {Security} {Research}.
\newblock In {\em Proceedings of the 2026 {CHI} {Conference} on {Human} {Factors} in {Computing} {Systems}}, {CHI} '26, pages 1--21, New York, NY, USA, April 2026. Association for Computing Machinery.

\bibitem{charmaz2006constructing}
Kathy Charmaz.
\newblock {\em Constructing grounded theory: {A} practical guide through qualitative analysis}.
\newblock sage, 2006.

\bibitem{serafini2023recruitment}
Raphael Serafini, Marco Gutfleisch, Stefan~Albert Horstmann, and Alena Naiakshina.
\newblock On the recruitment of company developers for security studies: Results from a qualitative interview study.
\newblock In {\em Nineteenth Symposium on Usable Privacy and Security (SOUPS 2023)}, pages 321--340, 2023.

\bibitem{kaur2022recruit}
Harjot Kaur, Sabrina Klivan, Daniel Votipka, Yasemin Acar, and Sascha Fahl.
\newblock Where to recruit for security development studies: Comparing six software developer samples.
\newblock In {\em 31st USENIX Security Symposium (USENIX Security 22)}, pages 4041--4058, 2022.

\bibitem{ortloff2025qualitative}
Anna-Marie Ortloff, Julia~Angelika Grohs, Simon Lenau, and Matthew Smith.
\newblock A qualitative study on how usable security and hci researchers judge the size and importance of odds ratio and cohen's d effect sizes.
\newblock In {\em Proceedings of the 2025 CHI Conference on Human Factors in Computing Systems}, pages 1--16, 2025.

\bibitem{strauss1998basics}
Anselm Strauss and Juliet Corbin.
\newblock Basics of qualitative research techniques.
\newblock 1998.

\bibitem{cole2022more}
Tom Cole and Marco Gillies.
\newblock More than a bit of coding:(un-) grounded (non-) theory in hci.
\newblock In {\em CHI Conference on Human Factors in Computing Systems Extended Abstracts}, pages 1--11, 2022.

\bibitem{strauss1990basics}
Anselm Strauss.
\newblock Basics of qualitative research: Grounded theory procedures and techniques, 1990.

\bibitem{urquhart2010putting}
Cathy Urquhart, Hans Lehmann, and Michael~D Myers.
\newblock Putting the ‘theory’back into grounded theory: guidelines for grounded theory studies in information systems.
\newblock {\em Information systems journal}, 20(4):357--381, 2010.

\bibitem{memon2017application}
Shumaila Memon, Sumera Umrani, and Habibullah Pathan.
\newblock Application of constant comparison method in social sciences: A useful technique to analyze interviews.
\newblock {\em Grassroots (1726-0396)}, 51(1), 2017.

\bibitem{mcdonald2019reliability}
Nora McDonald, Sarita Schoenebeck, and Andrea Forte.
\newblock Reliability and inter-rater reliability in qualitative research: Norms and guidelines for cscw and hci practice.
\newblock {\em Proceedings of the ACM on human-computer interaction}, 3(CSCW):1--23, 2019.

\bibitem{oktay2012grounded}
Julianne~S Oktay.
\newblock {\em Grounded theory}.
\newblock Oxford University Press, 2012.

\bibitem{grinter2010inter}
Beki Grinter.
\newblock Inter-rater reliability.
\newblock {\em Beki’s blog}, 2010.

\bibitem{muller2012grounded}
Michael~J Muller and Sandra Kogan.
\newblock Grounded theory method in human-computer interaction and computer-supported cooperative work.
\newblock {\em The Human--Computer Interaction Handbook}, 3, 2012.

\bibitem{campbell2013coding}
John~L Campbell, Charles Quincy, Jordan Osserman, and Ove~K Pedersen.
\newblock Coding in-depth semistructured interviews: Problems of unitization and intercoder reliability and agreement.
\newblock {\em Sociological methods \& research}, 42(3):294--320, 2013.

\bibitem{o2020intercoder}
Cliodhna O’Connor and Helene Joffe.
\newblock Intercoder reliability in qualitative research: debates and practical guidelines.
\newblock {\em International journal of qualitative methods}, 19:1609406919899220, 2020.

\bibitem{vollstedt2019introduction}
Maike Vollstedt and Sebastian Rezat.
\newblock An introduction to grounded theory with a special focus on axial coding and the coding paradigm.
\newblock In {\em Compendium for early career researchers in mathematics education}, pages 81--100. Springer, 2019.

\bibitem{lucero2015using}
Andr{\'e}s Lucero.
\newblock Using affinity diagrams to evaluate interactive prototypes.
\newblock In {\em IFIP conference on human-computer interaction}, pages 231--248. Springer, 2015.

\bibitem{emigh1997power}
Rebecca~Jean Emigh.
\newblock The power of negative thinking: The use of negative case methodology in the development of sociological theory.
\newblock {\em Theory and Society}, 26(5):649--684, 1997.

\bibitem{zeide2015student}
Elana Zeide.
\newblock Student privacy principles for the age of big data: Moving beyond ferpa and fipps.
\newblock {\em Drexel L. Rev.}, 8:339, 2015.

\bibitem{russell2018transparencystudentdata}
N~Cameron Russell, Joel~R Reidenberg, Elizabeth Martin, and Thomas~B Norton.
\newblock Transparency and the marketplace for student data.
\newblock {\em Va. JL \& Tech.}, 22:107, 2018.

\bibitem{dietzeEditorialDatasetsLearning-2016}
Stefan Dietze, George Siemens, Davide Taibi, and Hendrik Drachsler.
\newblock Editorial: {Datasets} for {Learning} {Analytics}.
\newblock {\em Journal of Learning Analytics}, 3(2):307--311, September 2016.
\newblock Number: 2.

\bibitem{kittoMoreReplicableContent-2023}
Kirsty Kitto, Catherine~A. Manly, Rebecca Ferguson, and Oleksandra Poquet.
\newblock Towards more replicable content analysis for learning analytics.
\newblock In {\em {LAK23}: 13th {International} {Learning} {Analytics} and {Knowledge} {Conference}}, {LAK2023}, pages 303--314, New York, NY, USA, March 2023. Association for Computing Machinery.

\bibitem{mtx_virginia}
Virginia~Union University.
\newblock Mtx group and virginia union university announce strategic ai-driven edtech partnership.
\newblock \url{https://www.vuu.edu/news/mtx-group-and-virginia-union-university-announce-strategic-ai-driven-edtech-partnership}, 2026.

\bibitem{ip2024rise}
Ken Ip.
\newblock The rise of edtech: Transforming education through entrepreneurial ventures.
\newblock {\em Advances in Online Education: A Peer-Reviewed Journal}, 3(2):177--193, 2024.

\bibitem{Maruf2026CanvasHack}
Ramishah Maruf, Emma Tucker, and CNN Newsource.
\newblock Canvas hack strands college students during finals week.
\newblock May 2026.
\newblock CNN article.

\bibitem{us-schools-data-breach}
Sam Cook.
\newblock {US} schools leaked 28.6 million records in 1,851 data breaches since 2005., 2021.

\bibitem{chavan2025anatomy}
Bhushan~Bhimrao Chavan, Vishalkumar Langaliya, and Ashish Dhone.
\newblock Anatomy of modern cyber threats: Case studies on the powerschool breach and ddos attacks in critical infrastructure.
\newblock In {\em International Conference of Global Innovations and Solutions}, pages 710--722. Springer, 2025.

\bibitem{Piazza}
Alex Tsai.
\newblock Piazza privacy concerns push some professors to other discussion forums.
\newblock \url{https://stanforddaily.com/2020/10/04/concerned-with-piazzas-data-privacy-management-some-professors-look-to-alternative-discussion-forums/#google_vignette}, 2020.

\bibitem{:2009:misclosure1}
Kelly~E Caine.
\newblock Supporting privacy by preventing misclosure.
\newblock In {\em Extended abstracts on human factors in computing systems}, {CHI} {EA} '09, pages 3145--3148, New York, NY, USA, 2009. ACM.

\bibitem{zeide_learner_2018}
Elana Zeide and Helen Nissenbaum.
\newblock Learner {Privacy} in {MOOCs} and {Virtual} {Education}.
\newblock {\em Theory and Research in Education}, 16(3):280--307, November 2018.

\bibitem{soloveDataWhatDataDoes2024}
Daniel~J. Solove.
\newblock Data {Is} {What} {Data} {Does}: {Regulating} {Based} on {Harm} and {Risk} {Instead} of {Sensitive} {Data}, January 2024.

\bibitem{citron2022privacyharms}
Danielle~Keats Citron and Daniel~J Solove.
\newblock Privacy harms.
\newblock {\em BUL Rev.}, 102:793, 2022.

\bibitem{gajavalliWhatsPrivacyGood-2025}
Sri~Harsha Gajavalli, Junichi Koizumi, and Rakibul Hasan.
\newblock What's {Privacy} {Good} for? {Measuring} {Privacy} as a {Shield} from {Harms} due to {Personal} {Data} {Use}, June 2025.
\newblock arXiv:2506.22787 [cs].

\bibitem{hartel_linkedin_2024}
Tobias~M. Härtel, Benedikt~A. Schuler, and Mitja~D. Back.
\newblock ‘{LinkedIn}, {LinkedIn} on the screen, who is the greatest and smartest ever seen?’: {A} machine learning approach using valid {LinkedIn} cues to predict narcissism and intelligence.
\newblock {\em Journal of Occupational and Organizational Psychology}, 97(4):1572--1602, 2024.
\newblock \_eprint: https://bpspsychub.onlinelibrary.wiley.com/doi/pdf/10.1111/joop.12531.

\bibitem{idris2024revolutionizing}
Mohamed~Diab Idris, Xiaohua Feng, and Vladimir Dyo.
\newblock Revolutionizing higher education: Unleashing the potential of large language models for strategic transformation.
\newblock {\em IEEe Access}, 12:67738--67757, 2024.

\bibitem{staabMemorizationViolatingPrivacy-2024}
Robin Staab, Mark Vero, Mislav Balunovic, and Martin Vechev.
\newblock Beyond memorization: violating privacy via inference with large language models.
\newblock 2024.

\bibitem{garfinkel_non-breach}
Simson~L. Garfinkel and Mary Theofanos.
\newblock Non-{Breach} {Privacy} {Events}.
\newblock {\em Technology Science}, 2018.

\bibitem{solow-niedermanInferenceEconomy}
Alicia Solow-Niederman.
\newblock Information {Privacy} and the {Inference} {Economy}.
\newblock {\em Northwestern University Law Review}, 117(2):357--424, October 2022.

\bibitem{hamiltonPrivateSidePublic-2022}
Laura~T. Hamilton, Heather Daniels, Christian~Michael Smith, and Charlie Eaton.
\newblock The {Private} {Side} of {Public} {Universities}: {Third}-party providers and platform capitalism.
\newblock June 2022.

\bibitem{the_case_of_canvas}
Roxana Marachi and Lawrence Quill.
\newblock The case of {Canvas}: {Longitudinal} datafication through learning management systems.
\newblock {\em Teaching in Higher Education}, 25(4):418--434, May 2020.
\newblock \_eprint: https://doi.org/10.1080/13562517.2020.1739641.

\bibitem{student-data-broker}
Kyle Barr.
\newblock Remote learning software tracked kids’ data to sell to brokers, 2022.

\bibitem{student-data-sold}
D~Samuelson.
\newblock Student data being sold to the highest bidder as privacy rights have gone down the drain, 2017.

\bibitem{google-classroom-lawsuit}
Alex Hern.
\newblock Google faces lawsuit over email scanning and student data, 2014.

\bibitem{student-are-product}
Joel SCHWARZ and Emily CHERKIN.
\newblock Student privacy laws remain the same, but children are now the product, August 2022.

\bibitem{la-protected-attribute}
Renzhe Yu, Hansol Lee, and Ren\'{e}~F. Kizilcec.
\newblock Should college dropout prediction models include protected attributes?
\newblock In {\em Proceedings of the Eighth ACM Conference on Learning @ Scale}, L@S '21, page 91–100, New York, NY, USA, 2021. Association for Computing Machinery.

\bibitem{la-robustness}
Oscar~Blessed Deho, Lin Liu, Jiuyong Li, Jixue Liu, Chen Zhan, and Srecko Joksimovic.
\newblock When the past != the future: Assessing the impact of dataset drift on the fairness of learning analytics models.
\newblock {\em IEEE Transactions on Learning Technologies}, 17:1007--1020, 2024.

\bibitem{la-dp}
Qinyi Liu, Ronas Shakya, Mohammad Khalil, and Jelena Jovanovic.
\newblock Advancing privacy in learning analytics using differential privacy.
\newblock In {\em Proceedings of the 15th International Learning Analytics and Knowledge Conference}, LAK '25, page 181–191, New York, NY, USA, 2025. Association for Computing Machinery.

\bibitem{la-synthetic-data}
Qinyi Liu, Mohammad Khalil, Jelena Jovanovic, and Ronas Shakya.
\newblock Scaling while privacy preserving: A comprehensive synthetic tabular data generation and evaluation in learning analytics.
\newblock In {\em Proceedings of the 14th Learning Analytics and Knowledge Conference}, LAK '24, page 620–631, New York, NY, USA, 2024. Association for Computing Machinery.

\bibitem{mazurek2013measuring}
Michelle~L Mazurek, Saranga Komanduri, Timothy Vidas, Lujo Bauer, Nicolas Christin, Lorrie~Faith Cranor, Patrick~Gage Kelley, Richard Shay, and Blase Ur.
\newblock Measuring password guessability for an entire university.
\newblock In {\em Proceedings of the 2013 ACM SIGSAC conference on Computer \& communications security}, pages 173--186, 2013.

\bibitem{2fa-attitude}
J~Dutson, D~Allen, D~Eggett, and K~Seamons.
\newblock Don't punish all of us: {Measuring} user attitudes about two-factor authentication.
\newblock In {\em 2019 {IEEE} european symposium on security and privacy workshops ({EuroS} {PW})}, pages 119--128, June 2019.

\bibitem{reynolds2020empirical}
Joshua Reynolds, Nikita Samarin, Joseph Barnes, Taylor Judd, Joshua Mason, Michael Bailey, and Serge Egelman.
\newblock Empirical measurement of systemic $\{$2FA$\}$ usability.
\newblock In {\em 29th USENIX Security Symposium (USENIX Security 20)}, pages 127--143, 2020.

\bibitem{ho2025understanding}
Grant Ho, Ariana Mirian, Elisa Luo, Khang Tong, Euyhyun Lee, Lin Liu, Christopher~A Longhurst, Christian Dameff, Stefan Savage, and Geoffrey~M Voelker.
\newblock Understanding the efficacy of phishing training in practice.
\newblock In {\em 2025 IEEE symposium on security and privacy (SP)}, pages 37--54. IEEE, 2025.

\bibitem{cohenFormalizingGDPRsNotion2020}
Aloni Cohen and Kobbi Nissim.
\newblock Towards formalizing the {GDPR}’s notion of singling out.
\newblock {\em Proceedings of the National Academy of Sciences}, 117(15):8344--8352, April 2020.

\bibitem{sunFaultsPitfallsImplementing2026}
Chen Sun, Nikolas Guggenberger, and Supreeth Shastri.
\newblock Faults and {Pitfalls} in {Implementing} the {Right} to be {Forgotten}.
\newblock {\em Communications of the ACM}, 69(6):50--59, May 2026.

\bibitem{landisMitigatingInferenceRisksNIST2024}
Christopher~B. Landis and Joshua~A. Kroll.
\newblock Mitigating {Inference} {Risks} with the {NIST} {Privacy} {Framework}.
\newblock {\em Proceedings on Privacy Enhancing Technologies}, 2024.

\bibitem{panoptic1}
Samantha Katcher, Stuart Shapiro, Ben Ballard, Katie Isaacson, Julie McEwen, and Shelby Slotter.
\newblock Privacy threat modeling for everyone: {MITRE} {PANOPTIC}.
\newblock 2024.

\bibitem{grosseMorePracticalThreat-2024}
Kathrin Grosse, Lukas Bieringer, Tarek~R. Besold, and Alexandre~M. Alahi.
\newblock Towards {More} {Practical} {Threat} {Models} in {Artificial} {Intelligence} {Security}.
\newblock pages 4891--4908, 2024.

\bibitem{carmichaelAIHealthSocial-2024}
Laura Carmichael, Steve Taylor, Adriane Chapman, and Michael Boniface.
\newblock {AI} in {Health} and {Social} {Care}: {A} {Methodology} for {Privacy} {Risk} {Modeling} and {Simulation}.
\newblock In {\em Companion {Proceedings} of the {ACM} {Web} {Conference} 2024}, {WWW} '24, pages 1150--1153, New York, NY, USA, May 2024. Association for Computing Machinery.

\end{thebibliography}
\end{document}